\documentclass[letterpaper]{article}
\usepackage[ccby]{aaai2027}
\usepackage[hyphens]{url}
\usepackage{graphicx}
\usepackage{natbib}
\usepackage{caption}
\usepackage{amsmath}
\usepackage{amsfonts,amssymb}
\usepackage{booktabs}
\usepackage{array}
\usepackage{multirow}
\title{BL3SS: Binaural Localization Beyond\\ Geometric Limitations and Room Reverberation}
\author {
    Hongju Jeong,
    Jung-Woo Choi\corresponding
}
\affiliations {
    Korea Advanced Institute of Science and Technology (KAIST)\\
    hongjuj0329@kaist.ac.kr, jwoo@kaist.ac.kr
}

\begin{document}

\maketitle

\begin{abstract}
Binaural localization aims to estimate sound source positions using only two acoustic sensors, providing a computationally efficient surrogate for human spatial hearing. However, human-level localization in complex auditory scenes has yet to be achieved, particularly in reverberant environments with multiple simultaneously active sources.
Since a binaural setup places two microphones along a single axis, geometric ambiguities such as front--back and elevation errors occur. Furthermore, localizing multiple overlapping sources remains challenging, as single-axis interchannel cues lack the spatial diversity required to discriminate concurrent sources. Resolving these structural ambiguities and multi-source interactions in diverse acoustic environments has largely been unaddressed in prior works.
To overcome these challenges, we introduce BL3SS (Binaural Localization for 3D Spatial Sounds), a novel framework designed for multi-source binaural localization. BL3SS reduces geometric ambiguities at the encoder level by combining a monaural encoder that captures channel-specific spectral cues with
an interaural fusion encoder
that dynamically models interaural relationships. Furthermore, we integrate the resulting spatial features into an object-centric framework to localize multiple sound sources simultaneously. Rigorous evaluations demonstrate that BL3SS successfully reduces directional ambiguities, exhibits strong robustness against room reverberation, and achieves superior multi-source localization performance that generalizes effectively to real-world environments.

\end{abstract}

\begin{links}
    \link{Code}{https://github.com/kaistss/BL3SS.git}
\end{links}
\section{Introduction}

Humans and animals can naturally localize sound using just two ears, effortlessly integrating subtle acoustic differences between incoming signals. 
Binaural microphones, designed to emulate this biological function in artificial systems, offer a compact, bio-inspired solution that is well suited for human-centered applications such as hearing aids, augmented-reality headsets, and robotics. Ultimately, grounding spatial hearing in its elemental two-sensor form serves as a crucial foundation for efficient spatial understanding.

\begin{figure}[t]
\centering
\includegraphics[width=0.45\columnwidth]{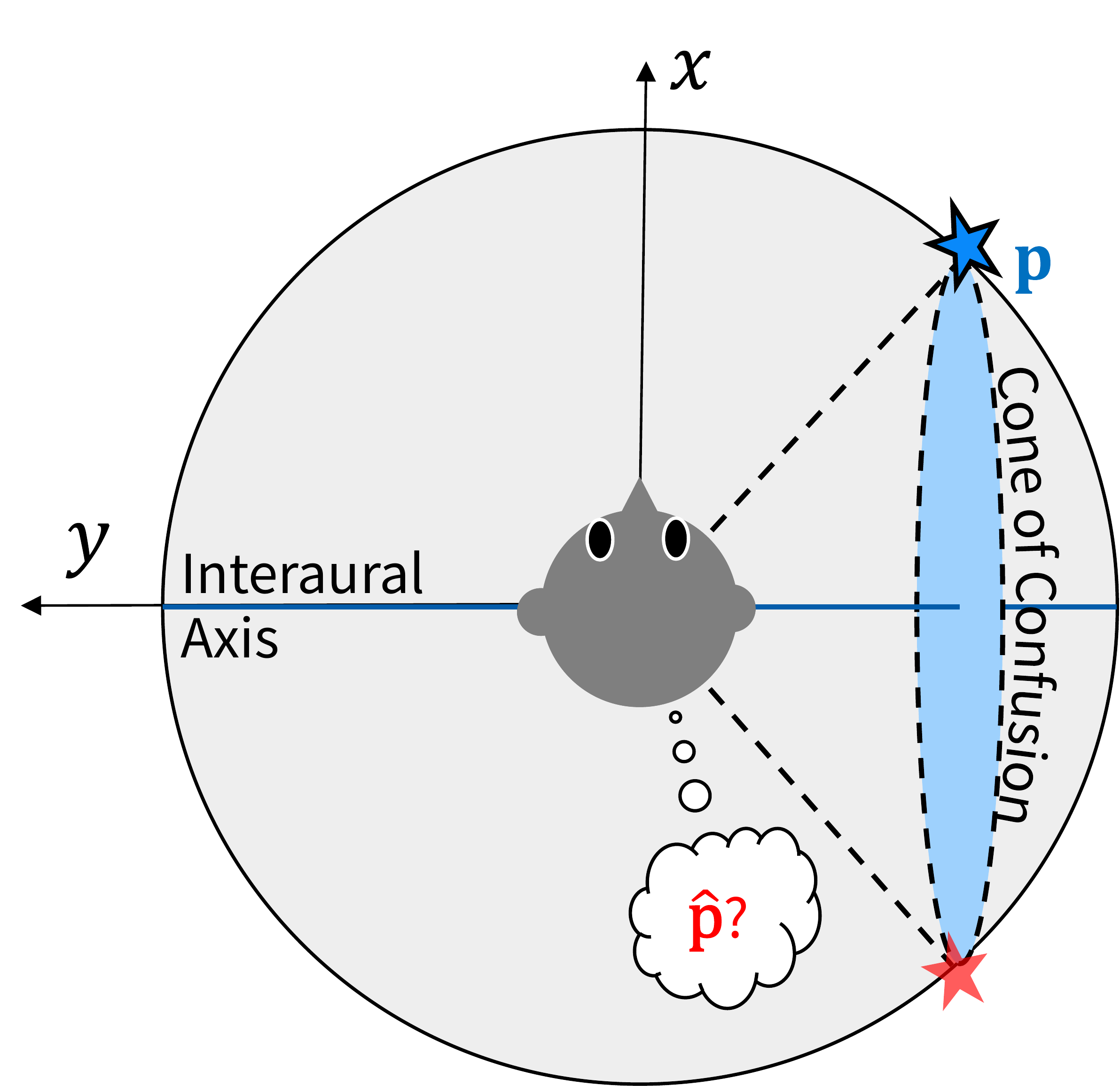}\hfill
\includegraphics[width=0.45\columnwidth]{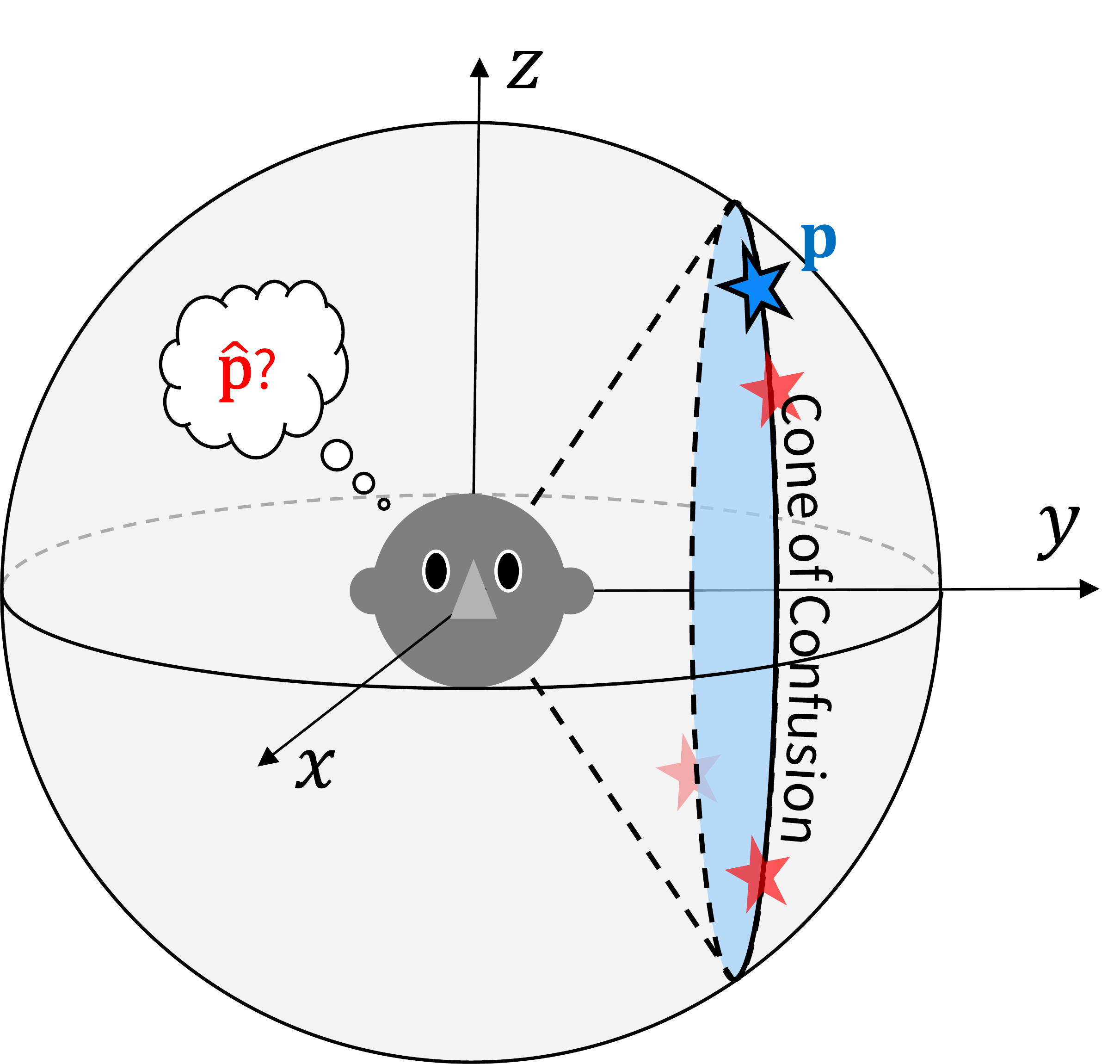}\par
{\small (a) Front--back confusion\hfill (b) Elevation ambiguity\par}
\caption{Geometric ambiguities on the cone-of-confusion: (a) Front--back confusion and (b) elevation ambiguity.}
\label{fig:cone_ambiguities}
\end{figure}

Despite its foundational role in spatial hearing, binaural localization is uniquely challenging because a two-channel setup faces three fundamental limitations. First, because both microphones lie on a single interaural
axis, directions on a cone around this axis yield similar
ITD and ILD cues under an idealized head model. These directions can therefore be difficult to distinguish using interaural cues alone, a
degeneracy known as the cone-of-confusion~\cite{COC}: a frontal source is confused with its mirror
image behind the head (front--back confusion), and sources at different elevations are
confused with one another (elevation ambiguity), as illustrated in Figure~\ref{fig:cone_ambiguities}.
Second, room reverberation distorts the fine monaural spectral cues that would otherwise resolve these ambiguities, making reverberation a primary bottleneck for accurate localization. 
Third, multi-source scenarios pose severe challenges, as a two-channel setup lacks sufficient spatial degrees of freedom to resolve multiple concurrent sources, especially when they are closely spaced.

The human auditory system resolves the cone-of-confusion by exploiting monaural spectral cues, direction-dependent 
spectral peaks and notches shaped by head and torso scattering modeled by the head-related transfer function (HRTF)~\cite{ME1}. 
These spectral cues help resolve front--back and elevation
ambiguities that interaural cues alone cannot resolve.
While dynamic head movements strongly support this process~\cite{BinMov}, humans can still partially resolve these ambiguities even when remaining stationary. 
We therefore focus on the more fundamental static-receiver setting, in which
the model must exploit these monaural fingerprints directly. However, reliably extracting these subtle spectral cues is difficult, and room reverberation further distorts them through spectral coloration, making accurate static binaural localization challenging.

Real-world acoustic scenes are naturally polyphonic, requiring a listener to localize several
overlapping sources at once, yet the two-channel input offers little spatial redundancy to tell them
apart. Motivated by object-centric approaches such as DeepASA~\cite{DeepASA}, we use a slot-based multi-output formulation in which each slot predicts a source's direction, distance, and activity. Unlike fixed spatial bins, this formulation permits multiple predictions within the same spatial sector, supporting the localization of closely spaced sources.

To address these limitations, we propose BL3SS (Binaural Localization for 3D Spatial Sounds), a framework integrating a novel binaural encoder with object-centric prediction for joint multi-source direction-of-arrival (DOA) and distance estimation.
BL3SS extracts monaural spectral fingerprints to reduce cone-of-confusion errors while maintaining robustness against room reverberation through dynamic interaural fusion. 
Its object-centric slots separate concurrent sources without relying on a fixed spatial grid. 
Furthermore, we evaluate BL3SS under a full-sphere protocol in unseen real-room environments, 
extending our evaluation with geometric-ambiguity-aware metrics that disentangle front--back confusion errors from pure angular localization errors.

Our main contributions are summarized as follows:
\begin{itemize}
    \item \textbf{Novel Binaural Architecture:}
    Our backbone operates directly on binaural complex spectrograms
    rather than precomputed binaural cues.
    It integrates weight-shared monaural encoding with cross-attention
    interaural fusion to improve localization accuracy while reducing
    cone-of-confusion errors.
    \item \textbf{Object-Centric Multi-Source Framework:} We adapt the object-centric formulation of DeepASA to binaural multi-source localization by integrating the proposed encoder with per-object task heads. By partitioning the encoded time-frequency features into object slots,
    the network estimates 3D direction and distance for up to three
    concurrent sources in our setup.
    \item \textbf{Ambiguity-Aware Cross-Room Evaluation:} We establish a rigorous evaluation protocol on full-sphere 3D datasets, including strictly unseen real-room reverberation. In addition, we formulate ambiguity-aware evaluation metrics that help distinguish front--back confusion from other localization errors, enabling a detailed analysis of binaural 3D perception.
\end{itemize}

\begin{figure}[!t]
\centering
\includegraphics[width=\columnwidth]{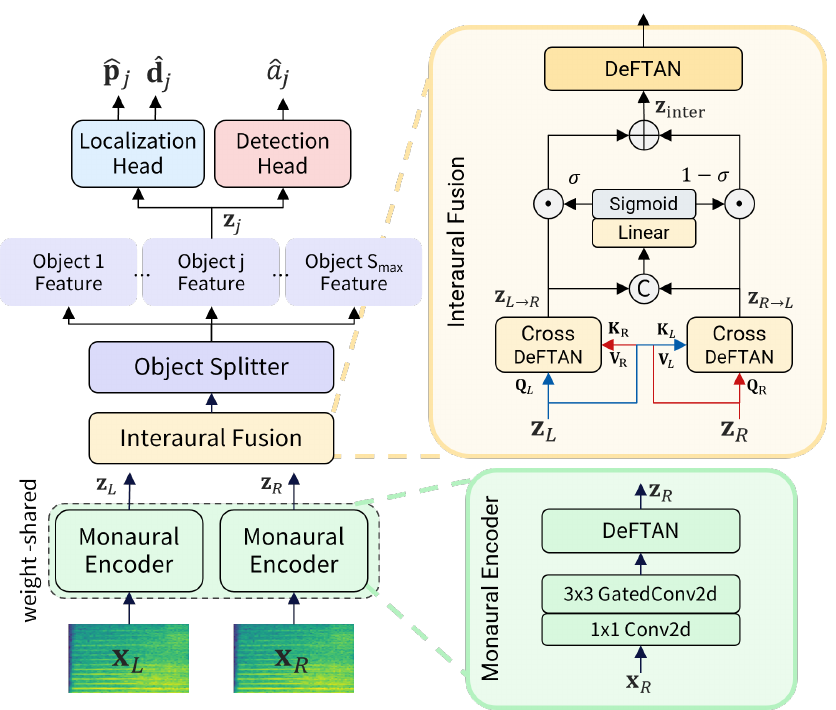}
\caption{Architecture of the proposed BL3SS framework.}
\label{fig:overall_architecture}
\end{figure}

\section{Related Works}

\paragraph{Lossy representations and limited monaural cue modeling.}
Effective binaural localization requires preserving the per-ear spectral cues that resolve
the cone-of-confusion, but existing architectures often do not fully exploit these cues.
On the representation side, existing methods pool spectra into Mel bands~\cite{SP1, DS1}, omit phase information~\cite{BM1}, use mean-magnitude spectra with IPD and ILD features~\cite{BinMov},
or use auditory filterbank representations with explicit interaural cue extraction~\cite{DeepEar, AuralNet, BiEAR}.
On the architectural side, methods that fuse channels before per-ear spectral modeling~\cite{SP1, DS1} may obscure ear-specific spectral fingerprints needed for 3D disambiguation. This motivates dedicated per-ear spectral modeling before fusion to retain cues relevant to 3D disambiguation.

\paragraph{Evaluation protocols.}
Evidence of generalization across unseen real rooms remains limited because evaluations rely on simulated acoustics~\cite{SP1, DS1, AuralNet} or reuse training-room acoustics in the main evaluation protocol~\cite{BM1}.
Even when real-room data are used, evaluations restrict azimuth coverage~\cite{DeepEar, BiEAR} or omit
elevation~\cite{BM1}, leaving full-sphere performance in real rooms unassessed.
These evaluations also provide limited diagnostic information, as overall localization metrics do not distinguish
front--back confusion from other angular errors.

\paragraph{Restricted multi-source formulations.}
The majority of binaural localization frameworks
remain limited to single-source scenarios. In multi-source settings, existing methods 
predominantly rely on binned spatial sectors~\cite{DeepEar, AuralNet, BiEAR} or 
frame-level track assignments such as multi-activity-coupled Cartesian DOA (multi-ACCDOA)~\cite{Shimada2022}. 
However, sector-based binning fails to separate multiple sources within the same spatial bin and becomes unstable at sector boundaries, while multi-ACCDOA couples source activity and direction into a single scaled vector, which destabilizes the direction estimate and requires per-frame track permutation that is prone to temporal inconsistency.
We therefore adopt DeepASA's object-centric formulation~\cite{DeepASA},
which supports multiple sources within a spatial sector
and predicts activity separately from direction.

\section{Our Approach}\label{sec:method}

BL3SS operates directly on raw complex spectrograms rather than pre-computed features, retaining both magnitude and phase information and avoiding feature-level loss. A weight-shared \textbf{monaural encoder} first extracts rich spectral cues from each ear channel. A \textbf{dynamic interaural fusion encoder} then integrates these monaural representations, explicitly modeling cross-ear relationships to capture interaural disparities. The resulting features are partitioned into object-centric representations up to the maximum source count, and passed to
task-specific heads that jointly estimate each object's \textbf{DOA}, \textbf{distance}, and \textbf{activity state}.

\paragraph{Lossless complex-domain representation.}
The 2-channel time-domain waveform generated from $S$ sound sources is transformed via STFT into left and right complex spectrograms. 
We stack the real and imaginary components along the feature dimension 
to form an input tensor $\mathbf{x}_{L,R}\in\mathbb{R}^{2 \times F \times T}$. 
This representation retains the per-bin magnitude for spectral notch detection and the full phase structure for low-frequency interaural phase alignments.

\paragraph{Monaural cue encoding by spectral sequence modeling.}
To capture subtle spectral fingerprints, each channel's complex spectrogram is processed 
independently by a weight-shared monaural encoder. 
Because HRTF-induced peaks and notches manifest as patterns across the spectrum, 
the encoder performs sequence modeling specifically along 
the frequency dimension. First, a Gated Convolutional Encoder processes each ear's spectrogram using a dual-branch gating mechanism (feature $\times$ gate)~\cite{GC1}, while patching the full spectrogram with a stride of 3 to mitigate computational redundancy. Next, factorized DeFTAN blocks~\cite{DF1} decouple temporal and 
spectral dynamics, where the frequency-processing branch employs frequency-axis sequence 
modeling (F-Mamba-FFN) across all frequency bins.
Frequency-axis modeling captures long-range spectral dependencies within each ear's representation. This produces monaural feature representations $\mathbf{z}_{L,R}\in\mathbb{R}^{C\times N_F \times N_T}$, where $C$ is the embedding dimension, and $N_F$ and $N_T$ are the patched frequency and time sizes.
These representations encode ear-specific spectral structure relevant to front--back and elevation disambiguation and serve as inputs for subsequent interaural cue extraction.

\paragraph{Dynamic interaural modeling using cross-attention and gated fusion.}
Rather than relying on fixed arithmetic subtractions or pre-computed binaural features 
that constrain feature representations, our interaural fusion encoder employs a Cross DeFTAN module 
to learn data-driven, dynamic cross-ear interactions (Figure~\ref{fig:overall_architecture}). Specifically, the module models inter-channel relations from both perspectives: applied with 
($\mathbf{Q}_L, \mathbf{K}_R, \mathbf{V}_R\in \mathbb{R}^{C \times N_F \times N_T}$), it produces the left-to-right representation $\mathbf{z}_{L \to R}\in\mathbb{R}^{C \times N_F \times N_T}$, 
while the reciprocal branch with ($\mathbf{Q}_R, \mathbf{K}_L, \mathbf{V}_L$) yields $\mathbf{z}_{R \to L}$. 
The factorized Cross DeFTAN module adaptively combines features
from the two ears at each time--frequency bin while
incorporating temporal and spectral context.
The resulting directional representations are adaptively merged via a learnable sigmoid gate~\cite{OSGN},
\begin{equation}
\mathbf{z}_{\mathrm{inter}} = \sigma \odot \mathbf{z}_{L \to R} + (1 - \sigma) \odot \mathbf{z}_{R \to L}.
\end{equation}
The fused representation is refined by a final DeFTAN block. The real-room ablations support the contribution of this adaptive fusion to localization accuracy in unseen reverberant rooms. 

\paragraph{Object-centric feature expansion for multi-source scenes.}
To resolve scenarios where multiple acoustic streams overlap,
the aggregated feature from the interaural fusion encoder is decoupled into up to $S_{\mathrm{max}}$ distinct object slots, each intended to capture a single sound entity~\cite{DeepASA}.
For object splitting, we simply apply a 2D convolution layer with $(3,3)$ kernels, which expands the embedding dimension from $C$ to $S_\mathrm{max}C$ and splits the resulting features into $S_{\mathrm{max}}$ object feature maps $\mathbf{z}_j\in\mathbb{R}^{C\times N_F \times N_T}$ ($j\in \{1,\cdots,S_{\mathrm{max}}\}$). 

\paragraph{Joint 3D localization and source activity detection via task heads.}
From each object-centric representation, two different task heads estimate DOA, distance, and source activity. A CRNN localization head predicts the source's direction at each time frame $t\in \{1,\cdots, T_m\}$ as a unit-norm directional vector $\hat{\mathbf{p}}_j(t)=[\hat{p}_{x,j}(t), \hat{p}_{y,j}(t), \hat{p}_{z,j}(t)]$, as well as the distance in the form of a probability vector $\hat{\mathbf{d}}_j(t)\in\mathbb{R}^D$ for $D$-class classification. 
A separate CRNN activity-detection head predicts frame-level activation $\hat{a}_j(t) \in [0, 1]$ of each object. Specific constructions of these heads are described in Supplement~A. 

\paragraph{Pairing ground-truth and prediction during training.}

During training, the estimated DOAs are paired with ground-truth DOAs using standard permutation-invariant training (PIT)~\cite{PIT}. For single-source scenes ($S{=}1$), we found that assigning the ground-truth source to the first object slot ($j=1$) yields more consistent training by reducing the instability in activity detection (see Supplement~B). In this way, the model is trained to consistently output the result to the first object slot for $S=1$. For other cases ($S\ge 2$), the standard PIT is applied without such manual anchoring. 
Because localization is our primary objective, the DOA loss of Eq.\,(\ref{eq:DOAloss}) is used as the pairing score for PIT.
During evaluation, predictions are matched to reference sources using DOA-based permutation-invariant alignment, without anchoring.

\paragraph{Training Objectives.}
To jointly optimize multi-source DOA estimation, distance estimation, and temporal activity detection, our network is trained using a multi-task loss:
\begin{equation}
\mathcal{L}_{\mathrm{total}} = \mathcal{L}_{\mathrm{DOA}} + \mathcal{L}_{\mathrm{dist}} + \mathcal{L}_{\mathrm{det}}
\end{equation}
All spatial losses are formulated at the frame level by default; for clip-level estimation, temporal pooling precedes
the task-specific MLPs.

First, the DOA loss ($\mathcal{L}_{\mathrm{DOA}}$) measures the angular distance $\mathcal{D}_{\mathrm{ang}}$ between the predicted direction $\hat{\mathbf{p}}_{j}(t)$ %
and ground-truth target $\mathbf{p}_j(t)$ %
averaged over active frames indicated by the ground-truth binary activity $a_{j}(t) \in \{0, 1\}$:
\begin{equation}
\mathcal{L}_{\mathrm{DOA}} = \frac{1}{N_{\mathrm{active}}} \sum_{j=1}^{S_{\mathrm{max}}} \sum_{t=1}^{T_m} a_{j}(t)  \mathcal{D}_{\mathrm{ang}}\left(\hat{\mathbf{p}}_{j}(t), \mathbf{p}_{j}(t)\right)
\label{eq:DOAloss}
\end{equation}
where $N_{\mathrm{active}} = \sum_{j,t} a_j(t)$ denotes the total number of active source frames, and
$\mathcal{D}_{\mathrm{ang}}(\hat{\mathbf{p}}, \mathbf{p}) = \arccos\!\left(\hat{\mathbf{p}}\cdot\mathbf{p}\right)$
is the great-circle angle between the two $L_2$-normalized direction vectors.

Second, the distance estimation loss ($\mathcal{L}_{\mathrm{dist}}$) formulates distance prediction as a $D$-class classification task. It is optimized via Cross-Entropy ($\mathcal{L}_{\mathrm{CE}}$) between the predicted distance probability vector $\hat{\mathbf{d}}_{j}(t)$ and the one-hot ground-truth distance class vector $\mathbf{d}_{j}(t)$ over active frames:
\begin{equation}
\mathcal{L}_{\mathrm{dist}} = \frac{1}{N_{\mathrm{active}}} \sum_{j=1}^{S_{\mathrm{max}}} \sum_{t=1}^{T_m} a_{j}(t)  \mathcal{L}_{\mathrm{CE}}\left(\hat{\mathbf{d}}_{j}(t), \mathbf{d}_{j}(t)\right)
\end{equation}

Finally, the source activity detection loss ($\mathcal{L}_{\mathrm{det}}$) trains frame-level source presence predictions using Binary Cross-Entropy ($\mathcal{L}_{\mathrm{BCE}}$) between the predicted activity probability $\hat{a}_{j}(t)$ and ground-truth activity $a_{j}(t)$:
\begin{equation}
\mathcal{L}_{\mathrm{det}} = \frac{1}{S_{\mathrm{max}} \cdot T_m} \sum_{j=1}^{S_{\mathrm{max}}} \sum_{t=1}^{T_m} \mathcal{L}_{\mathrm{BCE}}\left(\hat{a}_{j}(t), a_{j}(t)\right)
\end{equation}

\section{Results}

\subsection{Datasets}

\paragraph{Simulated Data for Training and Evaluation.}
We generate binaural audio mixtures using the Treble10~\cite{Treble10} corpus, which consists of $10$ acoustic rooms. To evaluate generalization under unseen reverberant environments, $7$ rooms are used for training 
while the remaining $3$ rooms are strictly reserved as unseen test environments.
Each room impulse response in Treble10 is provided as an $8$th-order Higher-Order Ambisonic (HOA) format, providing dense 3D spatial direction coverage; we decode these to binaural room impulse responses (BRIRs) 
using the Magnitude Least Squares method~\cite{MagLS}, preserving low-frequency interaural phase cues 
while matching high-frequency magnitudes. To cover diverse reverberant conditions, the reverberation time ($T_{60}$) 
ranges from $0.36$ to $1.58\,\text{s}$ in the training set and from $0.33$ to $1.89\,\text{s}$ in the test set. 
We also add the anechoic scenes to the training set, rendered with the KU100 HRTF~\cite{KU100hrtf}. Dry source signals are drawn from the AudioSet~\cite{AudioSet} balanced split, spanning 355 sound classes with diverse frequency characteristics, and convolved with the room impulse responses. Details of dataset construction are described in Supplement~C. 

Scenes contain one to three static sources, mixed dynamically without any minimum-separation constraint. 
The angular separation between sources falls below $45^{\circ}$ in $46\%$ of training scenes 
and $56\%$ of test scenes. We evaluate this setting to demonstrate how our framework overcomes 
the fundamental limitation of sector-based approaches and permits multiple source estimates within the same spatial sector.

\paragraph{Real-Room Data for Evaluation.}
To evaluate real-world performance, we test models on real-room BRIRs from the BBC~\cite{BBCbrir} and WDR~\cite{WDRbrir} datasets, examining how models trained exclusively on simulated data generalize to real reverberant acoustics. 
The BBC corpus provides full-azimuth coverage across multiple elevations, whereas WDR serves as a horizontal-plane benchmark with elevation restricted to $\approx 0^\circ$. WDR provides only a few fixed loudspeaker positions per room, limiting the diversity of multi-source configurations.
We therefore use BBC's 32-loudspeaker array for real-room multi-source evaluation and use WDR only for single-source evaluation. We evaluate direction and distance on BBC, while reporting direction-only results on WDR.

\paragraph{Benchmark Datasets for Baseline Comparison.}
For comparison with BiEAR~\cite{BiEAR}, we train the BL3SS encoder
on KEMAR-anechoic TIMIT~\cite{TUBerlinKEMAR,garofolo1993timit}
and test on measured meeting-room and lecture-hall
BRIRs~\cite{wierstorf2016b,wierstorf2016a}. For
SpatialAST~\cite{SP1} and DSpAST~\cite{DS1}, we use the Spatial Audio benchmark introduced by BAT~\cite{SP1}, rendering Matterport3D (MP3D) scenes with SoundSpaces~2.0~\cite{Matterport3D, SoundSpaces2}. 
The corresponding training and evaluation settings are detailed with the benchmark results.

\begin{table*}[t]
\centering
\small
\setlength{\tabcolsep}{3pt}
\begin{tabular*}{\textwidth}{@{\extracolsep{\fill}} ll*{10}{c}}
  \toprule
  Dataset & Model & Param.
  & $\mathrm{AD}\!\downarrow$
  & $\Delta\mathrm{Az}\!\downarrow$
  & $\Delta\mathrm{El}\!\downarrow$
  & $\mathrm{ER}_{20}\!\downarrow$
  & $\mathrm{FBC}\!\downarrow$
  & $\Delta\phi_y\!\downarrow$
  & $\Delta\mathrm{Az}_{\mathrm{PIT}}\!\downarrow$
  & $\mathrm{Dist.}\!\uparrow$
  & $\mathrm{RDE}\!\downarrow$ \\
  \midrule
  \multirow{9}{*}{Treble10}
    & BAST-Mamba
    & 26.1M & 27.00 & 22.19 & 16.96 & 44.61 & 17.27 & 9.66 & 12.92 & -- & -- \\
    & SpatialAST
    & 39.3M & 25.65 & 21.58 & 16.26 & 44.12 & 17.19 & 8.91 & 12.32 & 56.88 & 0.239 \\
    & DSpAST
    & 39.3M & 18.53 & 15.39 & 11.89 & 26.60 & 12.31 & 6.43 & 9.43 & 69.71 & 0.203 \\
    & Krause et al.
    & 2.7M & 19.65 & 15.56 & 13.33 & 30.33 & 13.37 & 5.43 & 9.11 & 62.35 & 0.210 \\
    & \textbf{BL3SS (Ours)}
    & 2.1M & \textbf{6.19} & \textbf{4.95} & \textbf{4.50}
    & \textbf{3.46} & \textbf{4.03} & \textbf{1.99}
    & \textbf{3.71} & \textbf{95.24} & 0.130 \\
    & \quad per-ear enc. $\to$ LR-stack
    & 1.8M & 7.78 & 6.10 & 5.69 & 5.69 & 5.41 & 2.20 & 4.39 & 94.64 & 0.130 \\
    & \quad F-Mamba $\to$ T-Mamba
    & 2.1M & 7.41 & 6.16 & 5.08 & 5.44 & 4.95 & 2.93 & 4.60 & 94.42 & \textbf{0.128} \\
    & \quad cross-attn $\to$ subtraction
    & 2.1M & 6.95 & 5.51 & 5.02 & 4.32 & 4.68 & 2.23 & 4.15 & 94.49 & 0.130 \\
    & \quad complex $\to$ log-magnitude
    & 2.1M & 10.51 & 8.63 & 7.20 & 10.30 & 6.96 & 3.92 & 6.16 & 89.38 & 0.133 \\
  \midrule
  \multirow{5}{*}{BBC (real)}
    & BAST-Mamba
    & 26.1M & 22.33 & 18.90 & 15.35 & 33.43 & 12.39 & 6.04 & 11.56 & -- & -- \\
    & SpatialAST
    & 39.3M & 24.78 & 21.83 & 16.18 & 40.21 & 13.16 & 7.55 & 12.95 & 0.94 & 0.586 \\
    & DSpAST
    & 39.3M & 18.28 & 15.58 & 12.43 & 24.70 & 9.45 & 6.22 & 10.91 & 4.26 & 0.417 \\
    & Krause et al.
    & 2.7M & 20.86 & 17.67 & 13.90 & 30.61 & 12.73 & 3.59 & 10.10 & 1.56 & 0.571 \\
    & \textbf{BL3SS (Ours)}
    & 2.1M & \textbf{13.88} & \textbf{11.12} & \textbf{9.95}
    & \textbf{17.81} & \textbf{6.48} & \textbf{2.61}
    & \textbf{7.34} & \textbf{45.70} & \textbf{0.162} \\
  \midrule
  \multirow{5}{*}{WDR (real)}
    & BAST-Mamba
    & 26.1M & 22.43 & 17.01 & 12.80 & 35.80 & 10.53 & 9.91 & 11.90 & -- & -- \\
    & SpatialAST
    & 39.3M & 27.98 & 20.43 & 17.25 & 52.45 & 11.93 & 12.37 & 13.32 & -- & -- \\
    & DSpAST
    & 39.3M & 18.71 & 13.97 & 10.40 & 27.71 & 9.85 & 9.05 & 10.00 & -- & -- \\
    & Krause et al.
    & 2.7M & 19.40 & 14.46 & 10.63 & 27.08 & 10.00 & 7.42 & 8.64 & -- & -- \\
    & \textbf{BL3SS (Ours)}
    & 2.1M & \textbf{11.96} & \textbf{8.35} & \textbf{6.70}
    & \textbf{17.44} & \textbf{5.13} & \textbf{6.32}
    & \textbf{6.67} & -- & -- \\
  \bottomrule
\end{tabular*}
\caption{Single-source localization results. Angular errors are reported in degrees; $\mathrm{ER}_{20}$, FBC, and Dist. in percentages; and RDE as a ratio. ``--'' marks unavailable metrics.}
\label{tab:doa}
\end{table*}

\subsection{Metrics}\label{sec:metrics}
We evaluate 3D localization using angular distance ($\mathrm{AD}$), azimuth error ($\Delta\mathrm{Az}$), and elevation error ($\Delta\mathrm{El}$), in degrees, together with the error rate ($\mathrm{ER}_{20}$), defined as the proportion of estimates with angular errors exceeding $20^\circ$. We additionally report the front--back confusion rate (FBC), the percentage of estimates in the incorrect front--back hemisphere~\cite{fischer2020fbc}. Distance estimation is evaluated using classification accuracy ($\mathrm{Dist.\ Acc}$) over five distance classes centered at $0.5$--$2.5\,\mathrm{m}$ in $0.5\,\mathrm{m}$ increments. We further report relative distance error (RDE),
$|\hat r-r|/r$, following the DCASE definition~\cite{DCASE2025Task3},
where $r$ is the reference distance and $\hat r$ is the
probability-weighted mean of the distance class centers.
RDE is averaged over single-source clips or matched source
pairs in multi-source evaluation. We evaluate source activity detection using frame-level localization recall ($\mathrm{LR}$) and F1 score, with an activation threshold of $0.5$ after slot--source alignment. Spatial and distance metrics are computed on ground-truth-active frames, irrespective of predicted activity.

\paragraph{Geometric-Ambiguity-Excluded Metrics.}
Geometric-ambiguity-excluded metrics isolate fine-grained angular precision from the physical binaural ambiguities inherent in a two-microphone array, namely the cone-of-confusion. Because such ambiguities produce large, discrete errors that dominate an averaged score, excluding them exposes the angular precision that aggregate metrics otherwise conceal.

\begin{itemize}
    \item \textbf{Cone-of-Confusion Deviation ($\Delta\phi_y$):} Measures how far a prediction strays from the correct interaural cone surface. It isolates this off-cone angular error by projecting direction vectors onto the interaural axis via $\phi_y(\mathbf{p}) = \arcsin(p_y)$.
    \begin{equation}
    \Delta\phi_{y,j}(t) = \frac{180^{\circ}}{\pi}\bigl|\phi_y(\hat{\mathbf{p}}_j(t)) - \phi_y(\mathbf{p}_j(t))\bigr|
    \end{equation}
    
    \item \textbf{Front--Back Permutation-Invariant Azimuth Error ($\Delta\mathrm{Az}_{\mathrm{PIT}}$):} 
    Measures the minimum azimuth error relative to either the reference direction $\mathbf{p}_j$ or its front--back mirrored counterpart 
    $\mathcal{M}(\mathbf{p}_j) = [-p_{x,j}, p_{y,j}, p_{z,j}]$:
    \begin{equation}%
    \begin{aligned}
    \Delta\mathrm{Az}_{\mathrm{PIT},j}(t) =  \min & \bigl\{ d_{\mathrm{az}}(\hat{\mathbf{p}}_j(t), \mathbf{p}_j(t)),\, \\ &d_{\mathrm{az}}(\hat{\mathbf{p}}_j(t), \mathcal{M}(\mathbf{p}_j(t)))\bigr\}
    \end{aligned}
    \end{equation}
    where $d_{\mathrm{az}}(\mathbf{a}, \mathbf{b})$ is the wrapped absolute azimuth difference between two directions.
\end{itemize}
Both $\Delta \phi_y$ and $\Delta\mathrm{Az}_{\mathrm{PIT}}$ are computed as the mean of their respective sample-level values over all sources and all active time frames in the test dataset. These metrics complement AD and FBC by measuring off-cone deviation and front--back-tolerant azimuth error, respectively.

\subsection{Training Details}
We implement BL3SS in PyTorch and train on one 
NVIDIA GeForce RTX 5090 GPU with a batch size of 16. The model is optimized with Adam using a 
learning rate of $1\times10^{-4}$ and no weight decay. We use cosine annealing over 150 epochs and select 
the best checkpoint by validation loss; early stopping is applied with a patience of 30 epochs.

By default, audio is resampled to $16\,\mathrm{kHz}$. The waveform is converted with STFT using a 640-sample window, a 320-sample hop, and a 640-point FFT. 
For ground-truth activity labels, a frame is active ($a_j(t)=1$) when its binaural RMS amplitude exceeds 30\% of the maximum for that source within the clip. This threshold makes the activity target invariant to global mixture gain after loudness normalization. 

\begin{figure*}[t]
    \centering
    \includegraphics[width=0.705\textwidth]{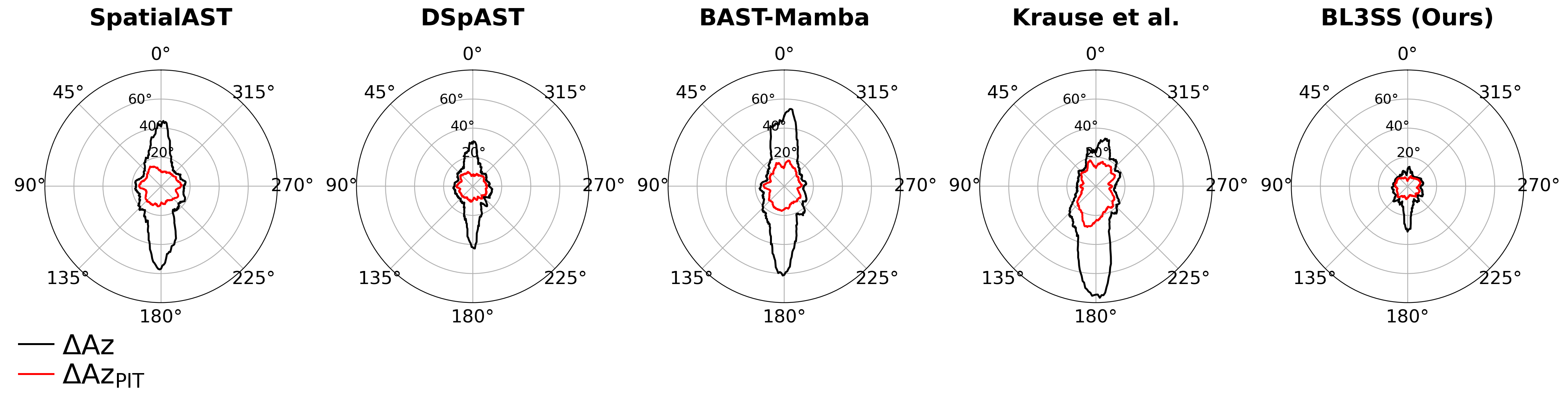}%
    \hfill
    \includegraphics[width=0.275\textwidth]{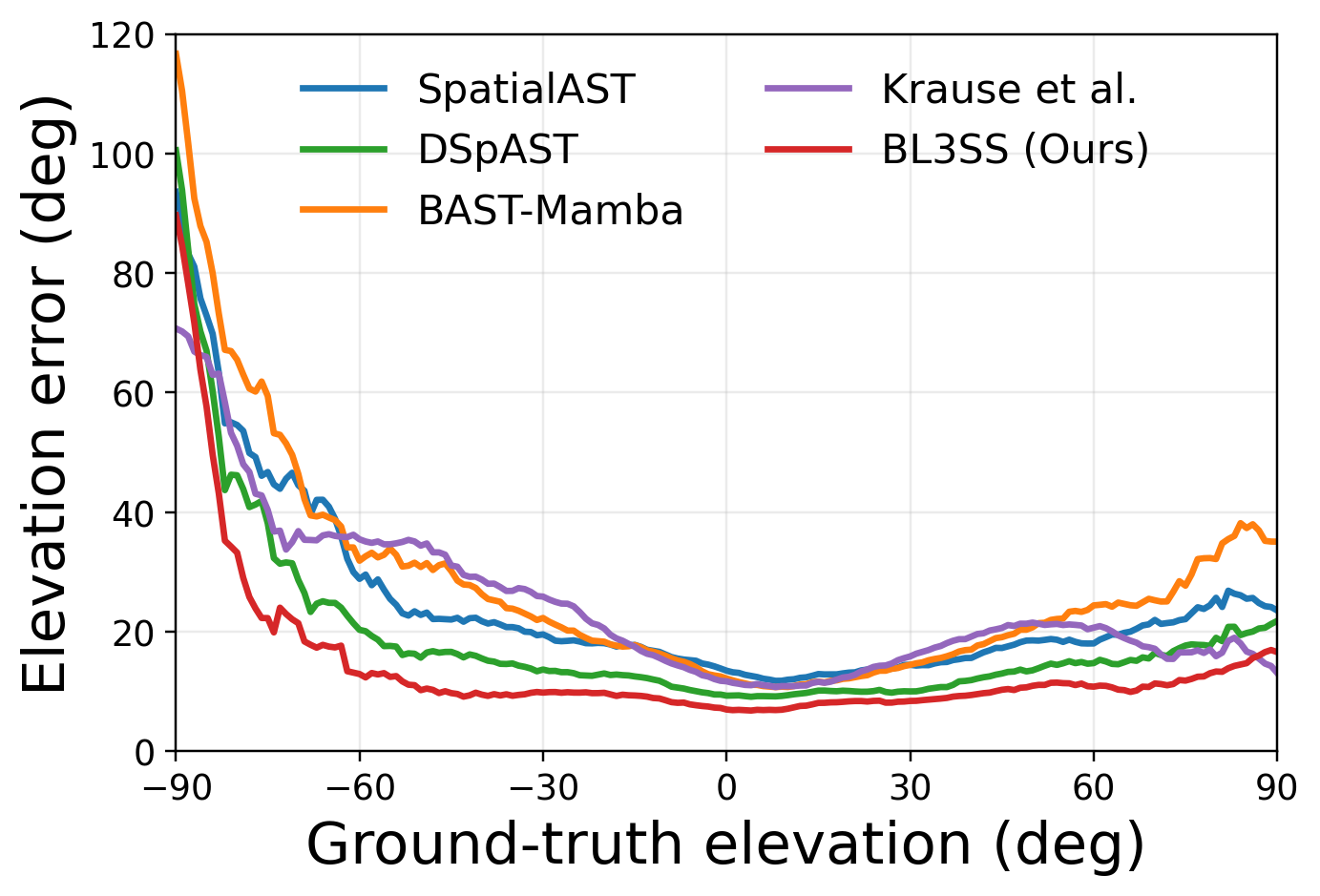}
    \caption{Direction-dependent spatial errors on the Treble10
    evaluation set.
    Left: Azimuth errors $\Delta\mathrm{Az}$ and
    $\Delta\mathrm{Az}_{\mathrm{PIT}}$ as functions of ground-truth
    azimuth across models.
    Right: Elevation error $\Delta\mathrm{El}$ as a function of
    ground-truth elevation.}
    \label{fig:spatial_errors_az_el}
\end{figure*}

\subsection{Static Single-Source Localization}\label{sec:experiments}

\paragraph{Model Configurations.}
Table~\ref{tab:doa} compares single-source localization performance across the simulated Treble10 test set and the real-room BBC and WDR corpora. To match the baselines' single-source setup, we adapt BL3SS by removing its object-splitter module and time-averaging features before the task-specific MLPs, yielding a single prediction per clip.
For DSpAST~\cite{DS1}, we retain only its spatial localization branch ($512$ channels), removing the event classification module. SpatialAST~\cite{SP1} is adapted to a matching feature dimensionality of $512$ channels, and both models are trained from scratch. BiEAR~\cite{BiEAR} is evaluated separately in Table~\ref{tab:benchmark_comparison} because its sector-based outputs are not directly comparable under continuous localization metrics.

\paragraph{Results and Analysis.}
BL3SS outperforms the compared baselines across all reported metrics on both simulated and real unseen rooms. Its consistently lower FBC rates indicate reduced front--back confusion. To assess whether the gains extend beyond confusion reduction, we examine the geometric-ambiguity-excluded errors, $\Delta\phi_y$ and $\Delta\mathrm{Az}_{\mathrm{PIT}}$. BL3SS also achieves the lowest values on both metrics, indicating improved angular precision even after accounting for geometric ambiguities.

Figure~\ref{fig:spatial_errors_az_el} further examines direction-dependent errors on Treble10. BL3SS exhibits a smaller gap between $\Delta\mathrm{Az}$ (black) and $\Delta\mathrm{Az}_{\mathrm{PIT}}$ (red) than the baselines, consistent with its lower FBC rate. BL3SS generally achieves lower elevation error than the baselines, although all models show a sharp increase below $-60^\circ$. This increase may partly reflect that this region accounts for about $1\%$ of the training data.

\paragraph{Ablation on the BL3SS encoder.}
Table~\ref{tab:doa} reports replacement ablations on Treble10 using comparable model configurations. We present these
results as representative of the similar trends observed across simulated and real-room datasets.

Each replacement degrades localization performance.
Early left--right stacking increases elevation error and FBC,
while replacing F-Mamba with T-Mamba increases both
ambiguity-excluded errors. These results support per-ear encoding and frequency-axis modeling for capturing
spectral structure relevant to geometric disambiguation.
Replacing complex spectrograms with log-magnitude inputs also increases errors, supporting the use of
complex-valued inputs. Finally, replacing cross-attention with subtraction degrades localization, supporting adaptive
interaural fusion. Together, these ablations support the contributions of the encoder's input representation,
per-ear processing, and cross-ear fusion.

Complementing the Treble10 ablations in Table~\ref{tab:doa}, we report additional results on
real-room datasets. Replacing per-ear encoding or F-Mamba increases WDR FBC from $5.1\%$ to $5.8\%$ and $7.5\%$, respectively, and BBC elevation error from $10.0^\circ$ to $10.7^\circ$ in both cases. These results support dedicated per-ear encoding and frequency-axis modeling for reducing front--back confusion and elevation errors.

On WDR, which spans reverberation times of $T_{60}=0.22$--$1.83\,\mathrm{s}$, replacing cross-attention with subtraction increases AD from $11.96^\circ$ to $12.79^\circ$, $\Delta\phi_y$ from $6.32^\circ$ to $6.51^\circ$, and $\Delta\mathrm{Az}_{\mathrm{PIT}}$ from $6.67^\circ$ to $6.90^\circ$, while FBC remains nearly unchanged ($5.13\%$ to $5.16\%$). These results support cross-attention's contribution to angular accuracy beyond
front--back confusion reduction in real reverberant rooms.

\begin{table*}[t]
\centering
\small
\setlength{\tabcolsep}{3pt}
{
\begin{tabular*}{\textwidth}{@{\extracolsep{\fill}} ll*{12}{c}}
  \toprule
  Dataset & Model & Src.
  & $\mathrm{AD}\!\downarrow$
  & $\Delta\mathrm{Az}\!\downarrow$
  & $\Delta\mathrm{El}\!\downarrow$
  & $\mathrm{ER}_{20}\!\downarrow$
  & $\mathrm{FBC}\!\downarrow$
  & $\Delta\phi_y\!\downarrow$
  & $\Delta\mathrm{Az}_{\mathrm{PIT}}\!\downarrow$
  & $\mathrm{Dist.}\!\uparrow$
  & $\mathrm{RDE}\!\downarrow$
  & $\mathrm{LR}\!\uparrow$
  & $\mathrm{F1}\!\uparrow$ \\
  \midrule
  \multirow{6}{*}{Treble10}
    & Krause et al. & 1
    & 27.20 & 22.79 & 16.65 & 50.34 & 18.49 & 12.10
    & 15.03 & 66.02 & 0.193 & 78.38 & 54.92 \\
    & \textbf{BL3SS (Ours)} &
    & \textbf{13.71} & \textbf{11.27} & \textbf{9.15}
    & \textbf{16.36} & \textbf{9.03} & \textbf{4.94}
    & \textbf{7.66} & \textbf{94.11} & \textbf{0.127}
    & \textbf{97.25} & \textbf{97.22} \\
    & Krause et al. & 2
    & 28.49 & 22.83 & 17.95 & 56.30 & 14.24 & 15.30
    & 18.57 & 53.73 & 0.302 & 57.68 & 58.89 \\
    & \textbf{BL3SS (Ours)} &
    & \textbf{18.90} & \textbf{15.47} & \textbf{12.13}
    & \textbf{31.37} & \textbf{10.99} & \textbf{9.65}
    & \textbf{12.32} & \textbf{75.80} & \textbf{0.228}
    & \textbf{63.06} & \textbf{62.87} \\
    & Krause et al. & 3
    & 39.24 & 36.13 & 20.54 & 69.85 & 25.85 & 19.58
    & 24.52 & 50.02 & 0.340 & 52.12 & 61.96 \\
    & \textbf{BL3SS (Ours)} &
    & \textbf{28.21} & \textbf{26.02} & \textbf{15.69}
    & \textbf{49.72} & \textbf{18.75} & \textbf{13.81}
    & \textbf{17.79} & \textbf{66.05} & \textbf{0.270}
    & \textbf{75.28} & \textbf{76.66} \\
  \midrule
  \multirow{6}{*}{BBC (real)}
    & Krause et al. & 1
    & 27.49 & 25.33 & 18.18 & 44.75 & 17.55 & 6.44
    & 13.81 & 0.83 & 0.546 & 85.74 & 65.76 \\
    & \textbf{BL3SS (Ours)} &
    & \textbf{16.83} & \textbf{12.48} & \textbf{12.79}
    & \textbf{24.18} & \textbf{9.37} & \textbf{3.92}
    & \textbf{8.83} & \textbf{46.61} & \textbf{0.162}
    & \textbf{96.68} & \textbf{96.96} \\
    & Krause et al. & 2
    & 29.76 & 23.57 & 20.46 & 60.25 & 11.92 & 14.04
    & 19.70 & 6.34 & 0.457 & 65.93 & 60.83 \\
    & \textbf{BL3SS (Ours)} &
    & \textbf{22.17} & \textbf{16.38} & \textbf{16.22}
    & \textbf{40.31} & \textbf{10.55} & \textbf{8.80}
    & \textbf{13.84} & \textbf{46.80} & \textbf{0.177}
    & \textbf{66.29} & \textbf{62.26} \\
    & Krause et al. & 3
    & 40.82 & 36.52 & 23.45 & 73.69 & 22.11 & 19.13
    & 26.27 & 6.43 & 0.404 & 66.79 & 68.74 \\
    & \textbf{BL3SS (Ours)} &
    & \textbf{33.85} & \textbf{29.51} & \textbf{21.17}
    & \textbf{60.13} & \textbf{20.26} & \textbf{13.98}
    & \textbf{21.13} & \textbf{46.50} & \textbf{0.179}
    & \textbf{79.97} & \textbf{76.10} \\
  \bottomrule
\end{tabular*}}
\caption{Multi-source localization results. LR and F1 are reported as percentages. Other metric units follow Table~\ref{tab:doa}.}
\label{tab:multisrc}
\end{table*}

\subsection{Object-Centric Multi-Source Localization}
As a multi-source baseline, we adapt the frame-level CRNN~\cite{BinMov} into a class-agnostic multi-ACCDOA formulation~\cite{Shimada2022} following the DCASE 2025 Task 3 SELD setup~\cite{DCASE2025Task3}. Instead of using a dedicated activity head like BL3SS, multi-ACCDOA infers source activity directly from the magnitude of each track's Cartesian vector. Specifically, the predicted vector is trained via an $L_2$ loss against an activity-scaled target (a unit vector for active sources and a zero vector when silent), and is normalized prior to angular evaluation. The distance head is trained identically to ours using a per-slot classification loss on active frames.

Table~\ref{tab:multisrc} presents multi-source localization across one-, two-, and three-source conditions, reporting per-source metrics computed after clip-level permutation-invariant slot-to-source alignment. Across both simulated (Treble10) and measured real-room (BBC) environments, BL3SS outperforms the multi-ACCDOA baseline on
every source count and metric.
This comparison reflects differences in both architecture and training objectives; controlled ablations in Supplement~D examine their respective contributions.

To assess temporal consistency of the clip-level alignment, we measure frame-level source retention by active slots.
Retention rates are $95$--$97\%$ for two-source scenes and $88$--$89\%$ for three-source scenes, indicating largely stable assignments with lower consistency at higher source counts.

\begin{figure}[t]
\centering
\includegraphics[width=0.8\columnwidth]{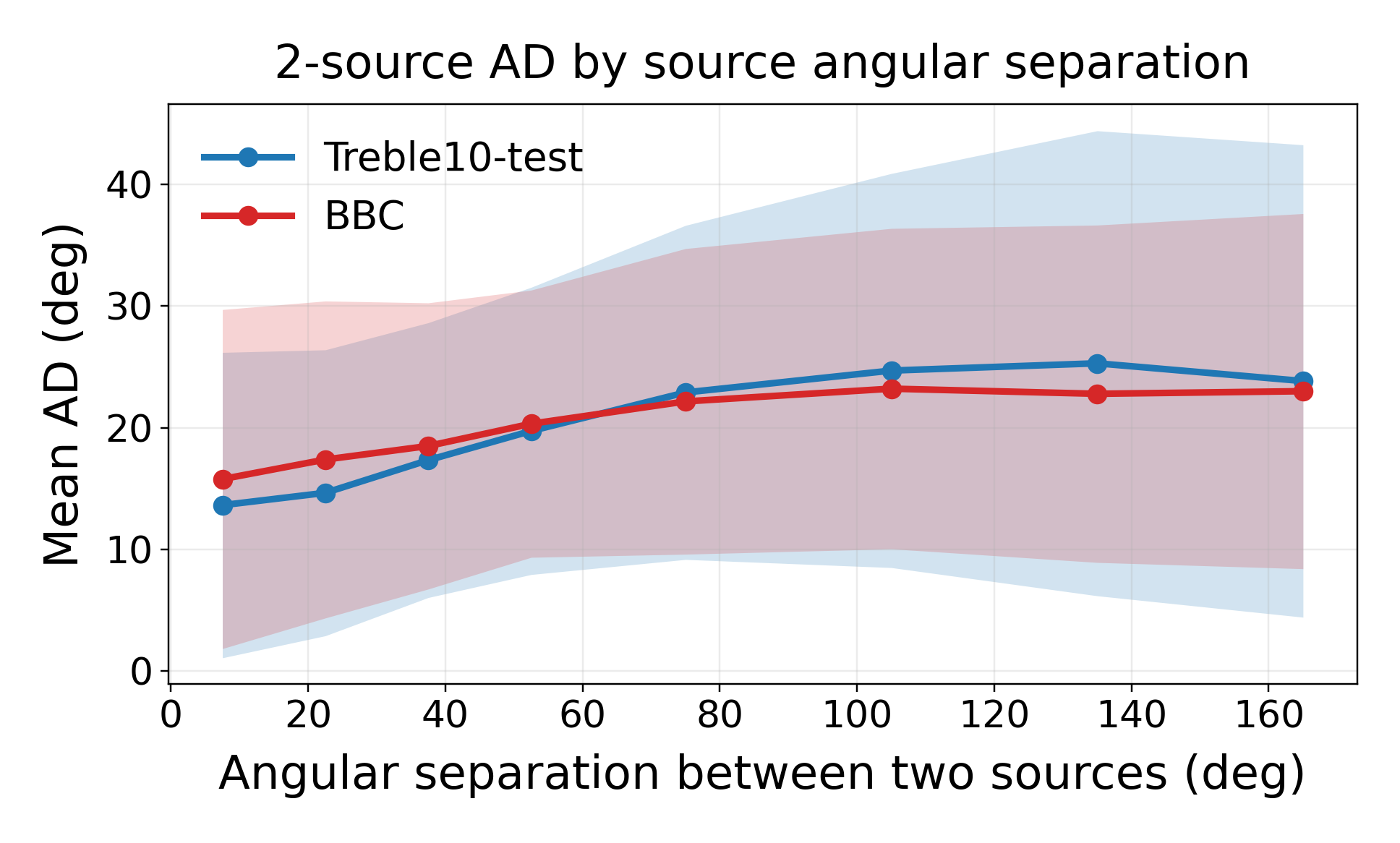}
\caption{Two-source angular distance (AD) as a function of the angular separation between the two
sources. Shaded bands denote $\pm1$ standard deviation.}
\label{fig:source_spacing}
\end{figure}

Figure~\ref{fig:source_spacing} analyzes how two-source AD varies with the sources' angular separation. 
Crucially, BL3SS maintains a low per-source AD even when two sources are separated by less than $45^{\circ}$. 
Unlike a sector-based head limited
to one prediction per sector, the slot-based formulation
permits multiple estimates within the same sector.
These results support its ability to localize closely spaced
sources in both simulated and real room conditions.

\begin{table}[t]
\centering
\small
\setlength{\tabcolsep}{4pt}
\begin{tabular*}{\columnwidth}{@{\extracolsep{\fill}} llcccc}
  \toprule
  \multicolumn{6}{c}{Spatial Audio Benchmark (Simulated, Single Source)} \\
  \midrule
  Room & Model & $f_s$
       & $\mathrm{AD}\!\downarrow$
       & $\mathrm{ER}_{20}\!\downarrow$
       & $\mathrm{DER}\!\downarrow$ \\
  \midrule
  \multirow{4}{*}{MP3D}
       & SpatialAST$^{\dagger}$ & \multirow{2}{*}{32k}
       & 17.87 & 24.43 & 32.50 \\
       & DSpAST$^{\dagger}$ &
       & 14.44 & 20.28 & 28.03 \\
       & \multirow{2}{*}{\textbf{BL3SS (Ours)}} & 32k
       & \textbf{10.11} & \textbf{14.16} & 18.37 \\
       & & 16k
       & 13.78 & 18.94 & \textbf{17.43} \\

  \midrule[\heavyrulewidth]
  \multicolumn{6}{c}{BiEAR Protocol (Real Rooms)} \\
  \midrule
  Room & Model & Src.
       & Det. $\!\uparrow$
       & Az MAE $\!\downarrow$
       & Dist. $\!\uparrow$ \\
  \midrule
  \multirow{6}{*}{\shortstack[l]{Meeting\\Room}}
       & BiEAR & \multirow{2}{*}{1}
       & 58.55 & 11.82 & 34.44 \\
       & \textbf{BL3SS (Ours)} &
       & \textbf{81.00} & \textbf{7.19} & \textbf{75.08} \\
       & BiEAR & \multirow{2}{*}{2}
       & 55.98 & 10.68 & 30.33 \\
       & \textbf{BL3SS (Ours)} &
       & \textbf{71.12} & \textbf{8.78} & \textbf{64.08} \\
       & BiEAR & \multirow{2}{*}{3}
       & 52.59 & 9.01 & 32.68 \\
       & \textbf{BL3SS (Ours)} &
       & \textbf{64.09} & \textbf{7.17} & \textbf{55.01} \\
  \midrule
  \multirow{6}{*}{\shortstack[l]{Lecture\\Hall}}
       & BiEAR & \multirow{2}{*}{1}
       & 75.15 & 8.51 & 26.11 \\
       & \textbf{BL3SS (Ours)} &
       & \textbf{91.39} & \textbf{5.77} & \textbf{85.41} \\
       & BiEAR & \multirow{2}{*}{2}
       & 70.29 & 9.06 & 22.55 \\
       & \textbf{BL3SS (Ours)} &
       & \textbf{88.10} & \textbf{6.02} & \textbf{76.80} \\
       & BiEAR & \multirow{2}{*}{3}
       & 67.37 & 8.79 & 20.13 \\
       & \textbf{BL3SS (Ours)} &
       & \textbf{79.61} & \textbf{6.15} & \textbf{64.62} \\
  \bottomrule
\end{tabular*}
\caption{Comparisons on baseline benchmark datasets. Sampling rates $f_s$ are given in Hz (k = $10^3$). $^{\dagger}$ denotes results reported in the original publications.}
\label{tab:benchmark_comparison}
\end{table}

\subsection{Localization on Baseline Benchmark Datasets}
We evaluate BL3SS on the baseline benchmark datasets using their respective evaluation protocols (Table~\ref{tab:benchmark_comparison}).
On the static single-source Spatial Audio benchmark, we compare BL3SS with SpatialAST and DSpAST using their official metrics: Angular Distance ($\mathrm{AD}$), Error Rate above $20^\circ$ ($\mathrm{ER}_{20}$), and Distance Error Rate ($\mathrm{DER}$). Both baselines are large-scale architectures (exceeding $80\mathrm{M}$ parameters with a 768-dimensional feature channel) that incorporate Sound Event Detection (SED) alongside localization tasks, and are trained on a massive dry-source corpus. In contrast, our evaluation focuses strictly on sound source localization, where BL3SS is trained using only the AudioSet balanced subset, roughly $1/100$ of their source pool. Despite using less training data, BL3SS at $16\,\mathrm{kHz}$
outperforms both $32\,\mathrm{kHz}$ baselines across all three
metrics. Increasing its sampling rate to $32\,\mathrm{kHz}$
further reduces AD from $13.78^\circ$ to $10.11^\circ$ and
$\mathrm{ER}_{20}$ from $18.94\%$ to $14.16\%$, while DER
increases from $17.43\%$ to $18.37\%$. The improved directional
accuracy suggests that BL3SS benefits from additional spectral
cues above $8\,\mathrm{kHz}$.

For BiEAR~\cite{BiEAR}, the binaural sector-based multi-source baseline, we isolate encoder performance by 
attaching its sector-wise prediction heads to the BL3SS encoder and retraining both models from scratch using BiEAR's official pipeline (KEMAR-anechoic TIMIT for training; meeting-room and lecture-hall scenes for testing). Under this controlled setup, BL3SS achieves superior performance on all metrics: detection accuracy ($\mathrm{Det.}$), azimuth error ($\mathrm{Az\ MAE}$), and distance accuracy ($\mathrm{Dist.}$) in both real-room environments. All real-room evaluations are strictly zero-shot, intentionally omitting environment-transfer steps (target-room BRIR fine-tuning, as in BiEAR) to rigorously measure generalization to unseen reverberations.

\subsection{Cross-HRTF Evaluation}
To assess generalization across HRTFs, we additionally evaluate the single-source models on Treble10 using MIT KEMAR~\cite{MITKEMAR} HRTFs without fine-tuning. AD increases for all models, although BL3SS retains the lowest AD of $33.4^\circ$, compared with approximately $41$--$45^\circ$ for the baselines. This shared degradation may reflect sensitivity to changes in head-specific spectral cues. Generalization to unseen HRTFs therefore remains a limitation.

\section{Conclusion}
We presented BL3SS, a binaural localization backbone that learns directly from the complex
spectrogram. The frequency-axis monaural encoder captures spectral cues
that help reduce cone-of-confusion errors, while adaptive
interaural fusion supports robustness to reverberation.
Object-centric slots and an activity detector enable
localization of one to three sources within a single model. 
Under full-sphere, geometric-ambiguity-aware evaluation, BL3SS
improves direction and distance estimation in unseen simulated and real rooms and outperforms the baselines in a controlled encoder-only comparison while remaining compact.

Two limitations motivate future work. First, BL3SS remains sensitive to HRTF mismatch despite generalizing across rooms. Improving transfer across listeners and devices therefore remains an important direction, motivating investigation of multi-HRTF training and listener-conditioned adaptation. Second, our formulation targets static sources.
Because BL3SS already localizes per frame, its architecture provides a basis for future evaluation on moving sources; we
adopted a problem statement tailored to the static case, and extending it to moving sources, which
pose their own distinct challenges, is the next step.

\section*{Acknowledgments}
This work was supported by the National Research Foundation of Korea (NRF) grant (No. RS-2024-00337945), the STEAM research grant (No. RS-2024-00464269) funded by the Ministry of Science and ICT of Korea government (MSIT), the BK21 FOUR program through the NRF grant funded by the Ministry of Education of Korea government (MOE), and Artificial intelligence industrial convergence cluster development project funded by the Ministry of Science and ICT(MSIT, Korea)\&Gwangju Metropolitan City.

\bibliography{aaai2027}

\clearpage
\appendix
\section{Supplement~A.}
\subsection{Architectural Detail on the Factorized DeFTAN Blocks}

\begin{figure}[!t]
\centering
\includegraphics[width=0.8\columnwidth]{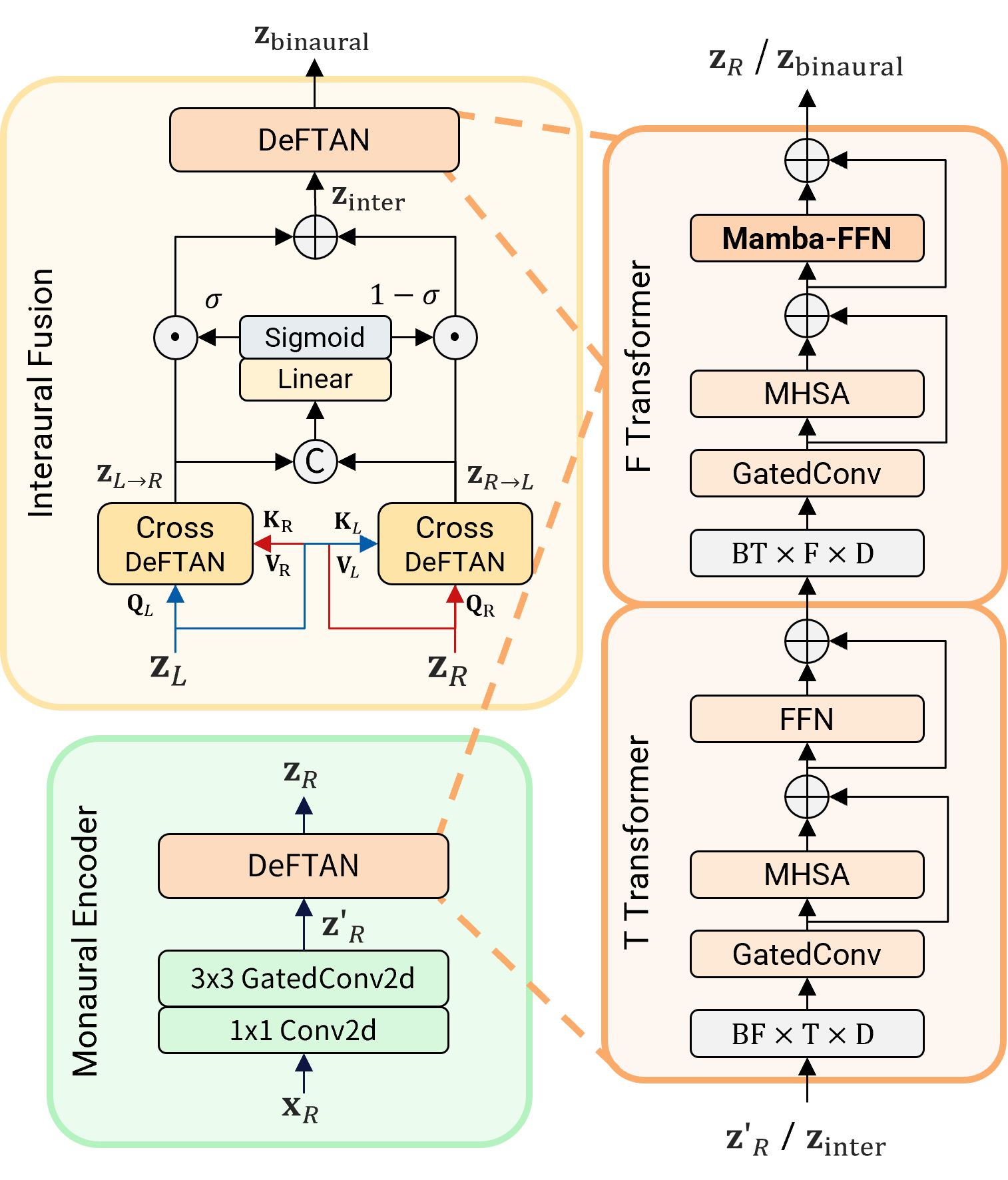}\par
    {\small (a) Self-attention DeFTAN}
\par

\includegraphics[width=0.9\columnwidth]{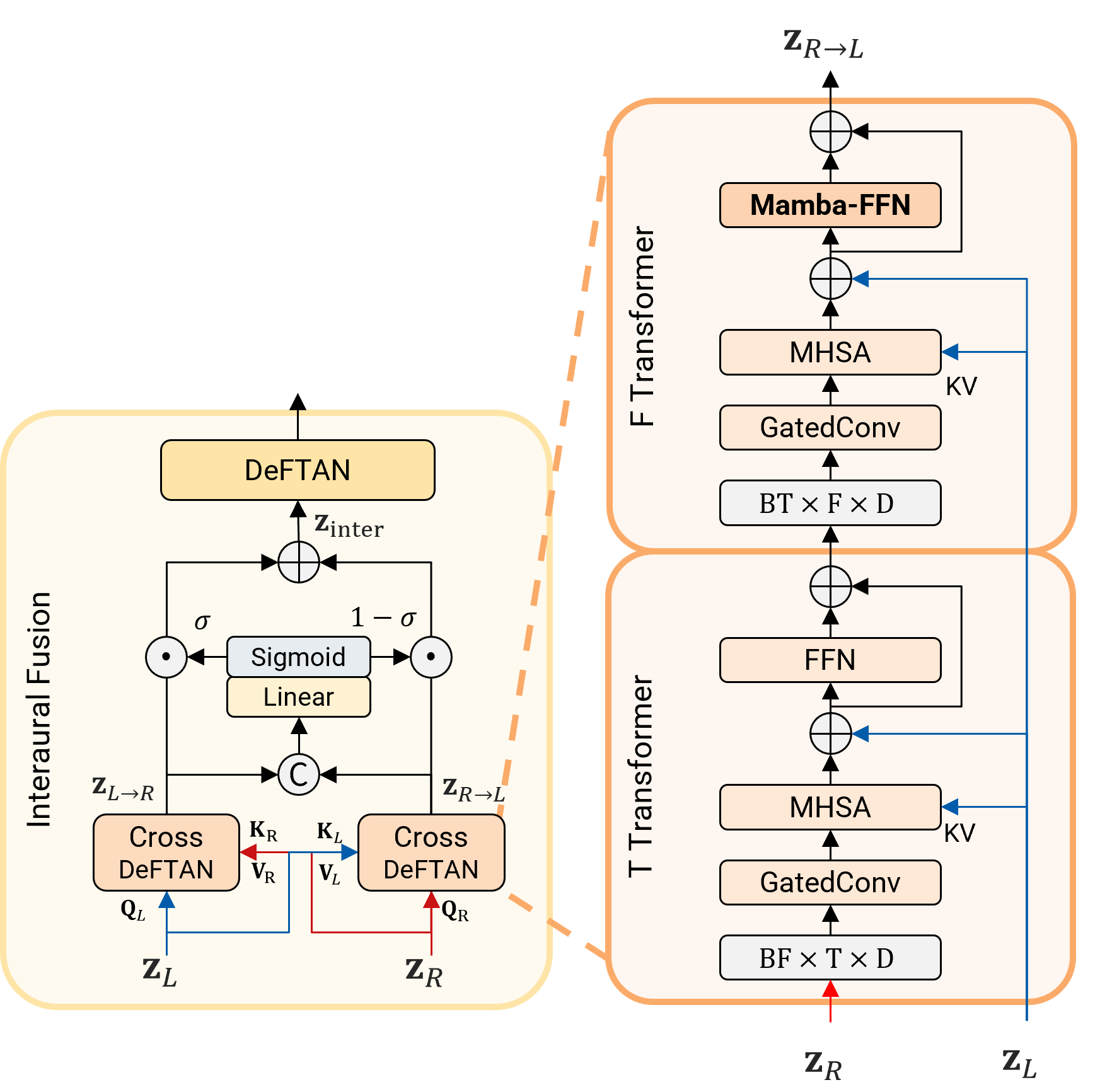}\par
    {\small (b) Cross-attention DeFTAN}
\par

\caption{The factorized DeFTAN block in its two modes. (a) Self-attention, used by the weight-shared
monaural encoder on each ear. (b) Cross-attention, used by the dynamic interaural fusion encoder,
where the query comes from one ear and the key/value from the other.}
\label{fig:deftan-blocks}
\end{figure}

BL3SS constructs its core attention blocks from the factorized DeFTAN~\cite{DeepASA} framework. A block attends over
the two-dimensional time--frequency plane separately; treats time as the sequence axis once, and treats frequency as the sequence once.
Depending on the key/value assignment, the DeFTAN block is instantiated differently for left/right intra-channel 
self-attention (Figure~\ref{fig:deftan-blocks}a) and inter-channel cross-attention (Figure~\ref{fig:deftan-blocks}b).

\paragraph{Self-attention blocks in the monaural encoder.}
Each ear's patched feature map $\mathbf{z}_{L,R}\in\mathbb{R}^{C\times N_F\times N_T}$ is processed by a stack 
of factorized DeFTAN blocks with weights shared across the left and right channels, ensuring that both ears are described in a common feature space.
Although built upon the core architecture of DeFTAN, BL3SS adopts a distinct Mamba-FFN configuration 
to better capture strong sequential features for spectral cues. Whereas the original DeFTAN deploys 
Mamba-FFN on the time axis, our factorized DeFTAN utilizes a conventional FFN for the time axis and 
replaces the frequency-axis FFN with Mamba-FFN. This structural shift allows the network to extract 
feature representations that are significantly more effective for localization, as demonstrated in Table 1 of the main text.
Consequently, each block preserves the output shape of $C\times N_F\times N_T$.

\paragraph{Cross-attention in the dynamic interaural fusion encoder.}
The dynamic interaural fusion encoder shares the exact factorized DeFTAN structure,
modifying only the query and key/value assignments to perform cross-attention between ears. 
Denoting the block operation as $\mathrm{DeFTAN}(\mathbf{q}, \mathbf{kv})$, the interaural
features are derived symmetrically with shared weights as
$\mathbf{z}_{L\to R} = \mathrm{DeFTAN}(\mathbf{z}_L, \mathbf{z}_R)$ and
$\mathbf{z}_{R\to L} = \mathrm{DeFTAN}(\mathbf{z}_R, \mathbf{z}_L)$.
Rather than relying on static difference operations, these two directional features are dynamically integrated via a gating mechanism.
The concatenated tensor $[\mathbf{z}_{L\to R}; \mathbf{z}_{R\to L}] \in \mathbb{R}^{2C \times N_F \times N_T}$ is transformed by a 
$1\times1$ convolution with sigmoid activation to project a full-resolution mixing gate $\mathbf{\sigma} \in (0,1)^{C\times N_F\times N_T}$.
The final fused representation is obtained via dynamic combination,
$\mathbf{z}_{\mathrm{inter}} = \mathbf{\sigma} \odot \mathbf{z}_{L\to R} + (1-\mathbf{\sigma}) \odot \mathbf{z}_{R\to L}$,
enabling precise spatiotemporal fusion for each time-frequency-channel bin.
Note that $\mathbf{\sigma}$ is a full tensor rather than a scalar or a per-channel vector: it carries one
independent mixing coefficient for every (channel, frequency, frame) triple.

\subsection{Architectural Detail on Task-Specific Heads}
\begin{figure}[!t]
\centering
\includegraphics[width=0.8\columnwidth]{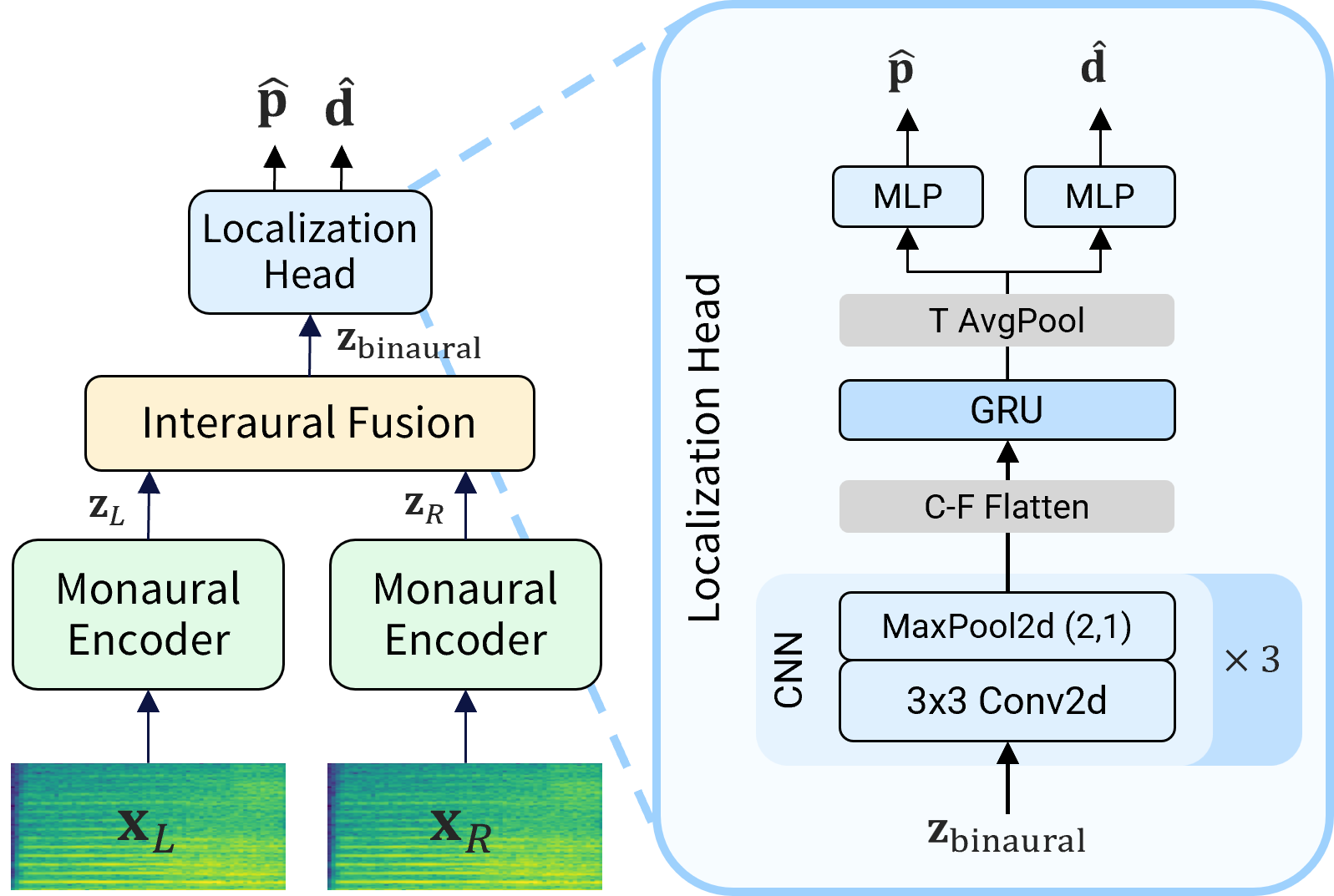}\par
    {\small (a) Per-clip single-source head}
\par

\includegraphics[width=0.8\columnwidth]{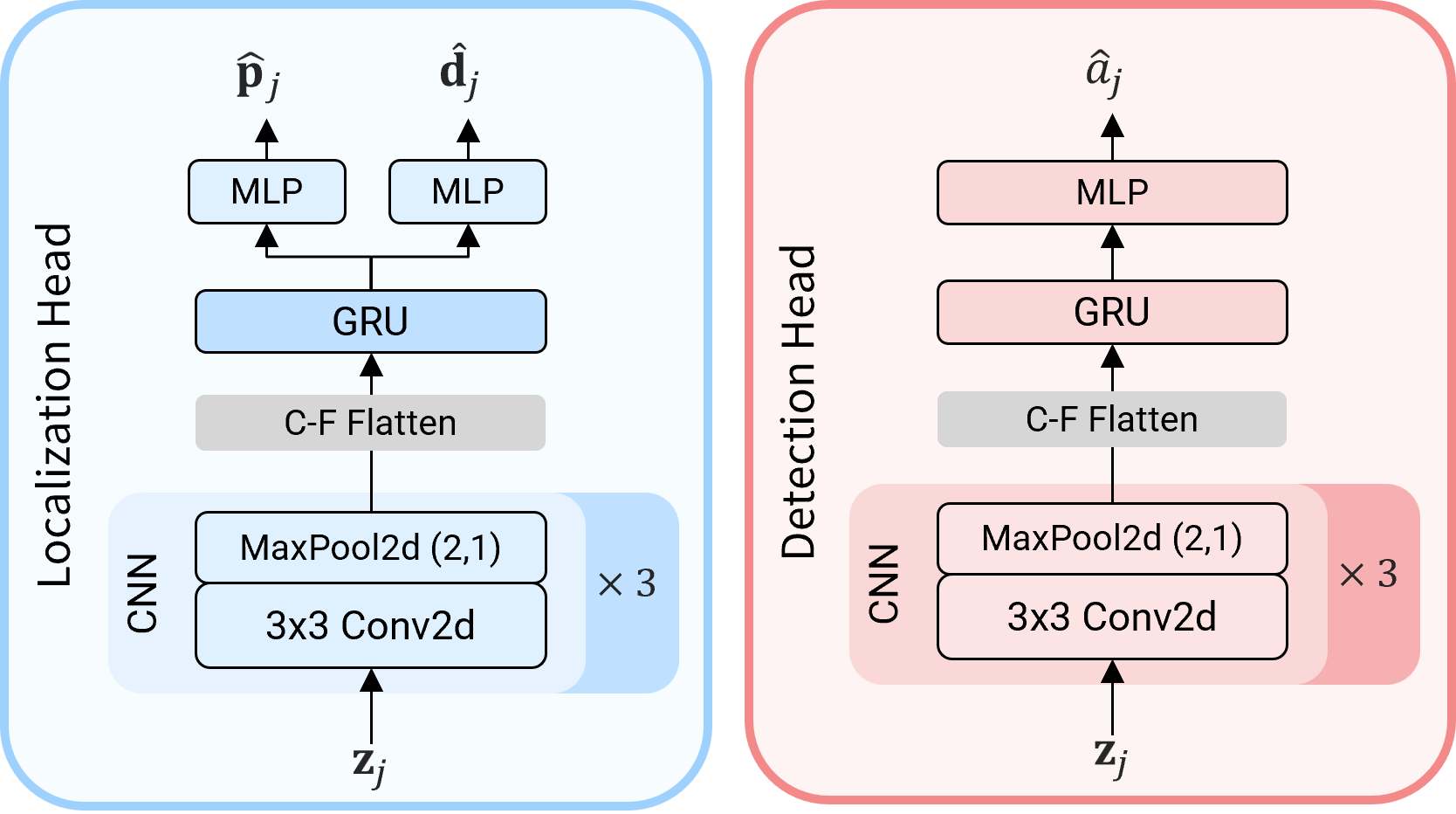}\par
    {\small (b) Per-frame multi-source heads}
\par

\caption{Task-specific heads. (a) Per-clip static single-source localization head. (b) Per-frame multi-source localization head and the detection head.}
\label{fig:heads}
\end{figure}

The proposed BL3SS uses the same encoder but changes only the task-specific heads for different experimental settings.
For the single-source experiments, a single direction per audio clip is estimated (Figure~\ref{fig:heads}a), matching the per-clip protocol of the baselines
we compare against~\cite{SP1, DS1, BM1}, whereas the per-frame model used for multi-source experiments estimate a direction, a
distance, and an activity state for every object slot at every frame. This section describes the two head configurations.

\paragraph{Per-clip static single-source localization.}
For the static single-source setting (Figure~\ref{fig:heads}a), the encoder output 
$\mathbf{z}_{\mathrm{binaural}}\in\mathbb{R}^{C\times N_F\times N_T}$ is fed into a CRNN-based localization head. 
Three convolutional blocks, each applying $3\times3$ convolutions and $2\times1$ max-pooling 
along the frequency axis, reduce the feature dimension to $\mathbb{R}^{C\times (N_F/8)\times N_T}$. 
The channel and frequency dimensions are then flattened to produce a sequence of $N_T$ frame embeddings, 
which are sequentially processed by a two-layer bidirectional GRU. Since the target DOA remains fixed 
throughout the clip, the GRU hidden states are average-pooled across the time axis to yield a single 
clip-level representation. Finally, this clip embedding is passed to parallel task MLPs to predict 
the unit-norm directional vector $\hat{\mathbf{p}}$ and the $D$-class distance logits $\hat{\mathbf{d}}$.
No activity head is required, as only a single source is active throughout the clip without the 
need to distinguish its activity from other potential sources.

\paragraph{Per-frame static multi-source localization.}
In the multi-source setting (Figure~\ref{fig:heads}b), the object splitter first yields $S_{\mathrm{max}}$ object 
feature per slot $\mathbf{z}_j \in \mathbb{R}^{C\times N_F\times N_T}$ ($j \in \{1, \dots, S_{\mathrm{max}}\}$), 
where each slot is independently decoded by weight-shared heads. The localization head employs the CRNN architecture described above, 
but without time pooling: the GRU output is retained as a length-$N_T$ sequence, allowing the direction and distance 
MLPs to emit per-frame estimates $\hat{\mathbf{p}}_j(t)$ and $\hat{\mathbf{d}}_j(t)$ for each slot. The detection head 
adopts a structurally identical but separately parameterized CRNN, terminating in a two-layer MLP that outputs a 
frame-level activity logit $\hat{a}_j(t)$.
A separate convolutional and recurrent path predicts source
activity independently of the direction-vector magnitude.
The efficacy of this design choice is validated through ablation studies in Supplement~D.

\section{Supplement~B.}
\subsection{Standard PIT vs. Single-Source Anchoring}

As described in the main paper, BL3SS pairs predictions with ground truth by permutation-invariant
training (PIT) for $S \ge 2$, but for single-source scenes ($S{=}1$) it anchors the lone active
source to the first object slot ($j{=}1$) instead of letting PIT choose. This supplement reports the
experiment behind that choice, with the results reported in Table~\ref{tab:abl-anchor}. The two variants are identical in architecture and training configurations; 
they differ only in how the training target is assigned when exactly one source is active. 
In both variants, the pairing score for PIT is the DOA loss, as in the main paper. The distinction 
below therefore concerns only whether the $S{=}1$ case is anchored.

\begin{itemize}
  \item \textbf{Standard PIT.} Permutation-invariant assignment for every source count, including
  $S{=}1$.
  \item \textbf{Single-source anchoring (proposed).} For $S{=}1$ the active source is always assigned to
  slot~$1$ and the remaining slots are supervised as inactive.
\end{itemize}

\begin{table*}[t]
\centering
\small
\setlength{\tabcolsep}{3pt}
{
\begin{tabular*}{\textwidth}{@{\extracolsep{\fill}} llcccccccccc }
  \toprule
  Dataset & Pairing rule & Src. & $\mathrm{AD}\!\downarrow$ & $\Delta\mathrm{Az}\!\downarrow$ & $\Delta\mathrm{El}\!\downarrow$ & $\mathrm{ER}_{20}\!\downarrow$ & $\Delta\phi_y\!\downarrow$ & $\Delta\mathrm{Az}_{\mathrm{PIT}}\!\downarrow$ & $\mathrm{Dist.}\!\uparrow$ & $\mathrm{LR}\!\uparrow$ & $\mathrm{F1}\!\uparrow$ \\
  \midrule
  \multirow{6}{*}{Treble10}
    & standard PIT           & 1 & \textbf{9.71} & \textbf{7.17} & \textbf{7.02} & \textbf{7.73} & \textbf{4.33} & \textbf{6.06} & 93.48 & 26.82 & 35.91 \\
    & \textbf{$+$ anchoring (proposed)} &   & 13.71 & 11.27 & 9.15 & 16.36 & 4.94 & 7.66 & \textbf{94.11} & \textbf{97.25} & \textbf{97.22} \\
    & standard PIT           & 2 & \textbf{18.75} & 15.52 & \textbf{12.05} & \textbf{30.98} & \textbf{9.31} & \textbf{12.20} & \textbf{76.02} & 59.09 & 61.29 \\
    & \textbf{$+$ anchoring (proposed)} &   & 18.90 & \textbf{15.47} & 12.13 & 31.37 & 9.65 & 12.32 & 75.80 & \textbf{63.06} & \textbf{62.87} \\
    & standard PIT           & 3 & 28.38 & 26.25 & 15.77 & \textbf{49.50} & \textbf{13.57} & \textbf{17.69} & 65.63 & 73.26 & 75.78 \\
    & \textbf{$+$ anchoring (proposed)} &   & \textbf{28.21} & \textbf{26.02} & \textbf{15.69} & 49.72 & 13.81 & 17.79 & \textbf{66.05} & \textbf{75.28} & \textbf{76.66} \\
  \midrule
  \multirow{6}{*}{BBC (real)}
    & standard PIT           & 1 & \textbf{10.53} & \textbf{7.67} & \textbf{8.54} & \textbf{11.38} & \textbf{3.71} & \textbf{7.15} & 46.02 & 23.64 & 33.38 \\
    & \textbf{$+$ anchoring (proposed)} &   & 16.83 & 12.48 & 12.79 & 24.18 & 3.92 & 8.83 & \textbf{46.61} & \textbf{96.68} & \textbf{96.96} \\
    & standard PIT           & 2 & \textbf{21.60} & \textbf{15.94} & 16.29 & \textbf{37.76} & \textbf{7.78} & \textbf{13.30} & 46.77 & \textbf{66.44} & \textbf{63.59} \\
    & \textbf{$+$ anchoring (proposed)} &   & 22.17 & 16.38 & \textbf{16.22} & 40.31 & 8.80 & 13.84 & \textbf{46.80} & 66.29 & 62.26 \\
    & standard PIT           & 3 & \textbf{33.79} & 29.54 & 21.18 & \textbf{57.52} & \textbf{12.89} & \textbf{20.19} & \textbf{46.85} & \textbf{81.45} & \textbf{76.89} \\
    & \textbf{$+$ anchoring (proposed)} &   & 33.85 & \textbf{29.51} & \textbf{21.17} & 60.13 & 13.98 & 21.13 & 46.50 & 79.97 & 76.10 \\
  \bottomrule
\end{tabular*}}
\caption{Single-source pairing: standard PIT versus anchoring the lone active source to
slot~$1$. The two variants are identical for $S \ge 2$; only the $S{=}1$ target assignment differs.}
\label{tab:abl-anchor}
\end{table*}

\paragraph{Single-source anchoring improves detection at the cost of angular accuracy.}
Table~\ref{tab:abl-anchor} compares standard PIT with single-source
anchoring. For $S \ge 2$, both variants use the same assignment
rule and achieve comparable angular errors. For $S{=}1$,
standard PIT yields lower angular errors but substantially
poorer activity detection: LR ranges from $23.64$ to $26.82\%$
and F1 from $33.38$ to $35.91\%$, whereas both exceed $96\%$
with anchoring. These results support single-source anchoring
as a practical trade-off under our DOA-based assignment,
improving activity detection despite increased angular error.
We therefore adopt anchoring for single-source training scenes.

\section{Supplement~C.}
\subsection{Dataset Construction and Evaluation Protocol}

\paragraph{Dry source from AudioSet}
Dry source signals are extracted from the AudioSet~\cite{AudioSet} balanced split for training
($20{,}550$ clips) and the testing ($18{,}887$ clips), ensuring no overlap
between training and test recordings.
All audio clips are resampled to $16$~kHz and truncated to $4$~s, with each rendered mixture being
RMS-normalized. For each training sample, a set of BRIRs and %
audio mixtures are dynamically
synthesized on the fly, rendering the effective size of the training dataset unbounded.
Conversely, the test set consists of a fixed, reproducible benchmark of $18{,}887$ clips. %
Table~\ref{tab:trainspec} summarizes the training configuration, and BRIR configurations are detailed in the following subsection. 

\begin{table}[t]
\centering
\small
\setlength{\tabcolsep}{4pt}
\begin{tabular*}{\columnwidth}{@{\extracolsep{\fill}} ll}
  \toprule
  Dry sources (AudioSet balanced)   & $20{,}550$ clips \\
  Simulated rooms (Treble10)        & $7$ \\
  Receiver positions                & $244$ (14--40 per room) \\
  Head orientations per receiver    & $360$ ($36$ az $\times$ $10$ el) \\
  Sources per receiver              & $5$ \\
  Total training BRIRs              & $439{,}200$ \\
  Scenes per epoch                  & $20{,}000$ \\
  Train/validation split            & $98\%$ / $2\%$ \\
  \bottomrule
\end{tabular*}
\caption{Training configuration.}
\label{tab:trainspec}
\end{table}

\paragraph{Simulated BRIRs (Treble10)}
Simulated room impulse responses are obtained from the Treble10~\cite{Treble10} corpus as $8$th-order 
higher-order ambisonic (HOA) signals. Each HOA response is decoded into a binaural room impulse response (BRIR) 
using provided code based on the magnitude least-squares (MagLS) method~\cite{MagLS} combined with the 
KU100 HRTF~\cite{KU100hrtf}, preserving interaural phase cues below the spatial aliasing frequency while matching 
magnitude responses above it. Seven of the ten rooms (Rooms 1, 3, 4, 6, 7, 8, and 9) are designated for training, 
while the remaining three (Rooms 2, 5, and 10) are held out for testing to evaluate performance in unseen acoustic 
environments. Additionally, anechoic scenes rendered directly with the KU100 HRTF are incorporated into the training 
dataset with a probability of $0.125$ across all training rooms.

\paragraph{Real-Room BRIRs (BBC and WDR)}
Real-room benchmarks are constructed from measured BRIRs provided by the BBC~\cite{BBCbrir} and 
WDR~\cite{WDRbrir} corpora. These corpora cover a more constrained set of spatial configurations, 
as summarized in Table~\ref{tab:realroom-spec}. The BBC corpus contains $32$ loudspeaker positions across 
five elevation angles from $-26^{\circ}$ to $+90^{\circ}$ at source distances ranging from $1.30$ to $3.01$~m, 
serving as 	our real-room test set with full-azimuth, multi-elevation coverage test set. 
The WDR corpus contains BRIRs measured in four rooms by rotating a dummy head at a fixed receiver position, with loudspeaker positions held fixed.
Its directions therefore vary
in azimuth alone; elevation never leaves the $0^{\circ}$--$2.7^{\circ}$ band, and no source
distance is annotated. WDR consequently serves as a horizontal-plane benchmark, and
distance-estimation metrics are excluded from this dataset.

\paragraph{Number of evaluated samples}
On Treble10 we evaluate the full test list of $18{,}887$ samples in every experiment. On the measured
corpora, the count depends on the task. For single-source evaluation, we use a fixed subset of 3,000 samples from each measured corpus. The multi-source protocol is different. A scene
is now a combination of positions, and the number of distinct spatial configurations therefore grows with the
source count, so a small subset would sample the space of two- and three-source geometries only
sparsely. We consequently evaluate the full $18{,}887$ scenes per source count on BBC as well.
WDR is used only for single-source evaluation, while BBC
serves as the measured-room benchmark for multi-source evaluation.

\begin{table}[t]
\centering
\small
\setlength{\tabcolsep}{4pt}
\begin{tabular*}{\columnwidth}{@{\extracolsep{\fill}} lccc}
  \toprule
   & Treble10 & BBC & WDR \\
  \midrule
  BRIR origin            & simulated & real & real \\
  Total BRIRs in test set & $154{,}800$ & $5{,}760$ & $2{,}880$ \\
  Elevation coverage     & full sphere & $-26^{\circ}$ to $+90^{\circ}$ & $\le 2.7^{\circ}$ \\
  Source distance (m)    & $0.5$--$2.5$ & $1.30$--$3.01$ & unknown \\
  \midrule
  \# single-source samples & $18{,}887$ & $3{,}000$ & $3{,}000$ \\
  \# multi-source samples & $18{,}887$ & $18{,}887$ & --- \\
  \bottomrule
\end{tabular*}
\caption{Test set configuration.}
\label{tab:realroom-spec}
\end{table}

\section{Supplement~D.}

\begin{table*}[t!]
\centering
\small
\setlength{\tabcolsep}{3pt}
{
\begin{tabular*}{\textwidth}{@{\extracolsep{\fill}} llcccccccccc }
  \toprule
  Dataset & Output formulation & Src. & $\mathrm{AD}\!\downarrow$ & $\Delta\mathrm{Az}\!\downarrow$ & $\Delta\mathrm{El}\!\downarrow$ & $\mathrm{ER}_{20}\!\downarrow$ & $\Delta\phi_y\!\downarrow$ & $\Delta\mathrm{Az}_{\mathrm{PIT}}\!\downarrow$ & $\mathrm{Dist.}\!\uparrow$ & $\mathrm{LR}\!\uparrow$ & $\mathrm{F1}\!\uparrow$ \\
  \midrule
  \multirow{6}{*}{Treble10}
    & ACCDOA objective & 1 & 27.20 & 22.79 & 16.65 & 50.34 & 12.10 & 15.03 & \textbf{66.02} & 78.38 & 54.92 \\
    & \textbf{separate heads (proposed)} &   & \textbf{20.17} & \textbf{16.47} & \textbf{13.13} & \textbf{30.96} & \textbf{6.07} & \textbf{9.81} & 64.95 & \textbf{91.90} & \textbf{86.57} \\
    & ACCDOA objective & 2 & 28.49 & 22.83 & 17.95 & 56.30 & 15.30 & 18.57 & \textbf{53.73} & 57.68 & 58.89 \\
    & \textbf{separate heads (proposed)} &   & \textbf{23.58} & \textbf{19.29} & \textbf{14.87} & \textbf{42.02} & \textbf{11.86} & \textbf{15.17} & 53.66 & \textbf{58.84} & \textbf{59.52} \\
    & ACCDOA objective & 3 & 39.24 & 36.13 & 20.54 & 69.85 & 19.58 & 24.52 & \textbf{50.02} & 52.12 & 61.96 \\
    & \textbf{separate heads (proposed)} &   & \textbf{34.17} & \textbf{31.80} & \textbf{18.09} & \textbf{59.27} & \textbf{16.66} & \textbf{21.45} & 49.89 & \textbf{68.05} & \textbf{71.77} \\
  \midrule
  \multirow{6}{*}{BBC (real)}
    & ACCDOA objective & 1 & 27.49 & 25.33 & 18.18 & 44.75 & 6.44 & 13.81 & 0.83 & 85.74 & 65.76 \\
    & \textbf{separate heads (proposed)} &   & \textbf{20.76} & \textbf{17.02} & \textbf{14.57} & \textbf{30.78} & \textbf{3.58} & \textbf{10.48} & \textbf{1.16} & \textbf{89.91} & \textbf{91.61} \\
    & ACCDOA objective & 2 & 29.76 & 23.57 & 20.46 & 60.25 & 14.04 & 19.70 & \textbf{6.34} & \textbf{65.93} & \textbf{60.83} \\
    & \textbf{separate heads (proposed)} &   & \textbf{23.74} & \textbf{17.83} & \textbf{17.20} & \textbf{45.07} & \textbf{10.23} & \textbf{15.51} & 5.31 & 58.60 & 57.92 \\
    & ACCDOA objective & 3 & 40.82 & 36.52 & 23.45 & 73.69 & 19.13 & 26.27 & \textbf{6.43} & 66.79 & 68.74 \\
    & \textbf{separate heads (proposed)} &   & \textbf{36.05} & \textbf{31.64} & \textbf{21.51} & \textbf{63.66} & \textbf{16.03} & \textbf{22.79} & 5.22 & \textbf{74.32} & \textbf{72.62} \\
  \bottomrule
\end{tabular*}}
\caption{Training objective ablation under the CRNN encoder of Krause et al. The first row of each group is the
CRNN baseline reported in the main paper.}
\label{tab:abl-crnn}
\end{table*}

\begin{table*}[t]
\centering
\small
\setlength{\tabcolsep}{3pt}
{
\begin{tabular*}{\textwidth}{@{\extracolsep{\fill}} llcccccccccc }
  \toprule
  Dataset & Output formulation & Src. & $\mathrm{AD}\!\downarrow$ & $\Delta\mathrm{Az}\!\downarrow$ & $\Delta\mathrm{El}\!\downarrow$ & $\mathrm{ER}_{20}\!\downarrow$ & $\Delta\phi_y\!\downarrow$ & $\Delta\mathrm{Az}_{\mathrm{PIT}}\!\downarrow$ & $\mathrm{Dist.}\!\uparrow$ & $\mathrm{LR}\!\uparrow$ & $\mathrm{F1}\!\uparrow$ \\
  \midrule
  \multirow{6}{*}{Treble10}
    & ACCDOA objective & 1 & 26.50 & 22.23 & 16.27 & 49.18 & 12.03 & 15.04 & \textbf{94.38} & 83.28 & 55.02 \\
    & \textbf{separate heads (proposed)} &   & \textbf{13.71} & \textbf{11.27} & \textbf{9.15} & \textbf{16.36} & \textbf{4.94} & \textbf{7.66} & 94.11 & \textbf{97.25} & \textbf{97.22} \\
    & ACCDOA objective & 2 & 26.77 & 21.15 & 17.25 & 54.39 & 14.36 & 17.09 & 75.10 & \textbf{63.63} & 61.87 \\
    & \textbf{separate heads (proposed)} &   & \textbf{18.90} & \textbf{15.47} & \textbf{12.13} & \textbf{31.37} & \textbf{9.65} & \textbf{12.32} & \textbf{75.80} & 63.06 & \textbf{62.87} \\
    & ACCDOA objective & 3 & 36.60 & 33.65 & 19.75 & 67.77 & 18.43 & 22.99 & 64.94 & 59.02 & 66.79 \\
    & \textbf{separate heads (proposed)} &   & \textbf{28.21} & \textbf{26.02} & \textbf{15.69} & \textbf{49.72} & \textbf{13.81} & \textbf{17.79} & \textbf{66.05} & \textbf{75.28} & \textbf{76.66} \\
  \midrule
  \multirow{6}{*}{BBC (real)}
    & ACCDOA objective & 1 & 23.84 & 17.47 & 18.32 & 43.69 & 7.79 & 13.15 & \textbf{46.69} & 87.19 & 55.66 \\
    & \textbf{separate heads (proposed)} &   & \textbf{16.83} & \textbf{12.48} & \textbf{12.79} & \textbf{24.18} & \textbf{3.92} & \textbf{8.83} & 46.61 & \textbf{96.68} & \textbf{96.96} \\
    & ACCDOA objective & 2 & 28.03 & 20.86 & 19.88 & 59.97 & 13.84 & 18.59 & \textbf{46.85} & \textbf{73.52} & \textbf{63.61} \\
    & \textbf{separate heads (proposed)} &   & \textbf{22.17} & \textbf{16.38} & \textbf{16.22} & \textbf{40.31} & \textbf{8.80} & \textbf{13.84} & 46.80 & 66.29 & 62.26 \\
    & ACCDOA objective & 3 & 39.29 & 34.49 & 23.62 & 74.03 & 18.95 & 25.92 & \textbf{46.81} & 70.72 & 71.24 \\
    & \textbf{separate heads (proposed)} &   & \textbf{33.85} & \textbf{29.51} & \textbf{21.17} & \textbf{60.13} & \textbf{13.98} & \textbf{21.13} & 46.50 & \textbf{79.97} & \textbf{76.10} \\
  \bottomrule
\end{tabular*}}
\caption{Training objective ablation under the BL3SS encoder. Each group's last row represents the proposed full model.}
\label{tab:abl-bear}
\end{table*}

\subsection{Ablations on Multi-Source Training Objectives}
The multi-source comparison in the main paper differs in two respects at once: BL3SS
replaces both the encoder (CRNN~\cite{BinMov} $\to$ BL3SS) and the output formulation (the ACCDOA
objective $\to$ separate direction and detection heads). This supplement varies one factor at a time. We hold
the encoder fixed and sweep the output formulation within each backbone, so that
Table~\ref{tab:abl-crnn} isolates the objective under the CRNN encoder and
Table~\ref{tab:abl-bear} isolates it under the BL3SS encoder. All numbers use the protocol of the
main paper: full-sphere Treble10 test rooms and the real-recorded BBC room, $18{,}887$ scenes per
source count, DOA-centered PIT slot--source alignment, an activity threshold of $0.5$, and spatial
metrics scored on ground-truth-active frames only.

\paragraph{Configurations.}
Each row denotes the following architecture and training objective. Every variant is trained with the
identical data pipeline and training configurations; only the listed factor changes.

\begin{itemize}
  \item \textbf{ACCDOA objective.} A class-agnostic adaptation of the Multi-ACCDOA~\cite{Shimada2022} 
  target formulation. Since prior literature lacks a baseline for binaural multi-source localization 
  without a dedicated activity head, we adopt the training objective of Multi-ACCDOA to construct 
  this baseline. Specifically, each track regresses a Cartesian vector whose norm represents activity; 
  the target is a unit vector for active sources and a zero vector for inactive ones, optimized via 
  an $L_2$ loss. No activity head is employed; during inference, a track is designated active if 
  its vector norm exceeds $0.5$, after which the vector is $L_2$-normalized for angular evaluation. 
  When paired with the CRNN encoder, this implementation follows the original formulation without 
  an object splitter, where a single head directly regresses all $S_{\mathrm{max}}$ tracks from 
  the intact encoder output, serving as the CRNN baseline in the main text. Under the BL3SS encoder, 
  the object splitter is retained to ensure that this variant differs from our full model solely in the 
  training objective.
  \item \textbf{Separate heads (proposed).} The activity--direction coupling is removed. The direction
  head regresses a unit-norm vector supervised by the angular loss on active frames only,
  and activity is predicted by an independent head. Throughout this sweep, the slot-anchoring rule of 
  Supplement~B is held fixed, so the comparison here concerns the output formulation alone. 
  BL3SS uses this formulation, with ablations reported for the CRNN encoder.
\end{itemize}

\paragraph{The objective accounts for part of the gap, the encoder for the rest.}
Within the CRNN encoder (Table~\ref{tab:abl-crnn}), decoupling activity from direction is worth a
large margin on its own: replacing the ACCDOA objective with separate heads lowers single-source $\mathrm{AD}$
from $27.20^{\circ}$ to $20.17^{\circ}$ on Treble10 and from $27.49^{\circ}$ to $20.76^{\circ}$ on BBC. 
The same ordering holds at two and three sources and on both ambiguity-excluded metrics.
Crucially, the decoupled CRNN still trails BL3SS by a wide margin ($20.17^{\circ}$ vs.\ $13.71^{\circ}$ $\mathrm{AD}$ at $S{=}1$), 
so the objective explains only part of the gap in the main paper and the remainder is attributable to the
encoder.

\paragraph{The same penalty appears under the BL3SS encoder.}
Table~\ref{tab:abl-bear} repeats the sweep with the encoder and the object splitter both held fixed,
so that the ACCDOA objective is the only thing that changes. The effect reproduces: single-source
$\mathrm{AD}$ increases ($13.71^{\circ}\to 26.50^{\circ}$ on Treble10,
$16.83^{\circ}\to 23.84^{\circ}$ on BBC) and $\mathrm{ER}_{20}$ roughly triples on Treble10
($16.36\%\to 49.18\%$), with the same ordering at two and three sources. Distance accuracy, by
contrast, is essentially unchanged in every row---at most $1.1$ points apart, and in either
direction---which is what we would expect if the degradation were specific to the coupled direction
target: distance is predicted by its own classification head in both variants and never enters the
ACCDOA vector.

\end{document}